%% file: holobound.tex
\documentclass[a4paper,11pt]{article}
\pdfoutput=1
\usepackage{jheppub}
\usepackage[T1]{fontenc}
\usepackage{tikz}
\usepackage{placeins}
\usetikzlibrary{arrows.meta}
\definecolor{resonantblue}{HTML}{0072B2}
\definecolor{extremalorange}{HTML}{D55E00}
\tikzset{resonant/.style={draw=resonantblue,line width=1.2pt},
         extremal/.style={fill=extremalorange,draw=extremalorange}}

\newcommand{\dd}{\mathrm{d}}
\newcommand{\conn}{\mathrm{conn}}
\newcommand{\diag}{\mathrm{diag}}
\newcommand{\hO}{\widehat{\mathcal{O}}}

\title{Revisiting holographic constraints on extremal cubic couplings}
\author{Filippo Revello}
\affiliation{Instituut voor Theoretische Fysica and Leuven Gravity Institute,\\
KU Leuven, Celestijnenlaan 200D, B-3001 Leuven, Belgium}
\emailAdd{filippo.revello@kuleuven.be}
\abstract{We revisit the assumptions underlying a recently
proposed constraint on extremal bulk couplings in scale-separated
AdS vacua, dual to holographic CFTs at large central charge $c$.
While uniform large-$c$ factorisation of certain exact primaries
is a sufficient condition for the vanishing of leading extremal
cubic couplings, this condition is not established by bulk loop
counting alone due to resonant mixing between one- and
two-particle states. For an isolated extremal arrangement, we
show that it suffices to impose factorisation on a single mixed
four-point function. We also identify a weaker sufficient
condition in terms of an $O(1/c)$ bound on the binding energies
of two-particle states in AdS units, and discuss its interpretation in terms of clouds of light bosons. Our analysis accommodates subleading
large-$c$ corrections that arise already at tree level in the
bulk, such as $\alpha'$ effects. We conclude by discussing
possible counterexamples with and without scale separation,
with particular attention to Freund--Rubin vacua and DGKT.
}

\begin{document}
\maketitle
\flushbottom

\section{Introduction}

It has long been hoped that holography could provide new tools to
\emph{independently} check and constrain anti-de Sitter (AdS) vacua
of interest to string phenomenology~\cite{Polchinski:2009ch,Conlon:2018vov,Conlon:2020wmc,Lust:2022lfc,Bena:2024are,Montero:2024qtz,Apers:2025pon,Apers:2026lgi,Apers:2026ahu},
in particular those admitting a parametric separation between the AdS
and Kaluza--Klein (KK) scales. Candidate constructions exhibiting this property include the AdS
vacua of KKLT~\cite{Kachru:2003aw},
the Large Volume Scenario (LVS)~\cite{Balasubramanian:2005zx},
DGKT compactifications~\cite{DeWolfe:2005uu}, and AdS$_3$ vacua
in type IIA and type IIB~\cite{Farakos:2020phe,VanHemelryck:2025qok},
as well as heterotic and type I string
theory~\cite{Tringas:2025bwe,Miao:2025rgf}.
This question has become particularly sharp in recent years, given
the difficulties encountered in establishing the validity of the
approximations used in constructing these vacua, prompting a wave
of criticism within the Swampland programme~\cite{Lust:2019zwm}.
These difficulties are typically exacerbated by the fact
that such constructions often have minimal or no supersymmetry,
leaving them susceptible to a wide range of (often unknown)
corrections.\footnote{For supersymmetric vacua, R-symmetry arguments
favour fewer than five bulk dimensions and $\mathcal N\le1$ in four
dimensions; see ref.~\cite{Cribiori:2022trc} for weak-gravity obstructions
to scale separation and ref.~\cite{Montero:2022ghl} for the obstruction
to extreme scale separation.}

Such vacua are also of intrinsic interest in holography, as their
putative dual conformal field theories (CFTs) would have a finite set
of light single-particle operators separated by a parametric gap from
the operators dual to the KK tower~\cite{Collins:2022nux}.
However, tree-level crossing symmetry is already built into the
correlators generated by a local AdS effective action and therefore
does not by itself establish its ultraviolet
consistency~\cite{Heemskerk:2009pn}. Further information can arise
from loop-level unitarity, as illustrated in ref.~\cite{Alday:2019qrf}.

More recently, a concrete proposal along these lines was made in
ref.~\cite{Bobev:2025yxp}, which argued that large-$c$ factorisation (with $c$ the
CFT central charge) imposes a nontrivial consistency condition on
bulk cubic couplings corresponding to (super-)extremal operator arrangements.
The latter are defined as triplets of scalar operators whose tree-level
conformal dimensions satisfy $\Delta_i^{(0)}=\Delta_j^{(0)}+\Delta_k^{(0)}+2n$ with $n\in\mathbb Z_{\geq0}$. For their dual bulk scalars $\phi_i,\phi_j,\phi_k$, the proposed condition is
\begin{equation}
 c_{ijk}^{\prime(0)}\equiv
 \left[c_{ijk}+\frac12\sum_{\mathrm{cyc}(i,j,k)}
 (m_i^2-m_j^2-m_k^2)d_{ijk}\right]^{(0)}=0.
 \label{eq:intro-cubic}
\end{equation}
Here $c_{ijk}$ and $d_{ijk}$ multiply $\phi_i\phi_j\phi_k$ and
$\phi_i\partial_\mu\phi_j\partial^\mu\phi_k$ in the bulk action, with
the overall gravitational factor removed and the conventions of
eq.~\eqref{eq:action}; $m_i$ are masses in AdS units and $(0)$
denotes the leading large-$c$ limit.
Surprisingly, the condition is satisfied through nontrivial cancellations
in rigid ($h^{2,1}=0$) supersymmetric DGKT
compactifications~\cite{Bobev:2025yxp,Revello:2026opc,Revello:2026yla}.
Its failure in DGKT examples with $h^{2,1}>0$ motivated the suggestion
that some non-rigid constructions might face additional holographic
obstructions, if the proposed criterion applies. It is also violated in selected type-II AdS$_3$ and AdS$_4$ models, where it can however be restored by enlarging
the orbifold group to project out the participating
scalars~\cite{Revello:2026eqp}. (Super-)extremal arrangements typically arise in vacua with integer conformal dimensions, as in DGKT and related AdS$_4$
vacua~\cite{Conlon:2021cjk,Apers:2022zjx,Apers:2022tfm,Apers:2022vfp,Plauschinn:2022ztd,Apers:2026ahu}
and in scale-separated AdS$_3$ vacua~\cite{Arboleya:2024vnp,Farakos:2025bwf}
(see, however, ref.~\cite{Quirant:2022fpn} for type IIA flux vacua with
non-integer dimensions).
More recently, scale-separated type IIB AdS$_3$ flux vacua with integer
dimensions but without (super-)extremal arrangements were constructed in
ref.~\cite{Arboleya:2026irl}, while ref.~\cite{Aggarwal:2026hkw} found
nonvanishing extremal couplings in DGKT-type vacua on a smooth Calabi--Yau.

In this work we clarify which assumptions are needed to turn
large-$c$ factorisation into a constraint on extremal cubic couplings.
The central issue is that the extremal relation makes a one-particle
state degenerate with a two-particle state at leading order, allowing
even a weak cubic interaction to mix them substantially. The exact
CFT primaries therefore need not coincide with the operators associated
with the free bulk one-particle basis. Requiring selected exact
primaries to retain the usual large-$c$ scaling of unit-normalised
correlators uniformly near degeneracy is an additional assumption,
which we refer to as generalised factorisation. We show why bulk loop
counting does not establish this assumption and determine how it
constrains mixing for both distinct and (pairwise) identical light constituents. In particular, for an isolated extremal arrangement it suffices to impose
generalised factorisation on a single connected four-point function,
involving two copies of the heavy primary and two copies of one light
constituent, without any assumption on the extremal three-point function
itself.

This analysis also suggests a weaker assumption that implies the vanishing of the extremal cubic couplings at leading order in $c$. The mixing that modifies the $ijj$ or $ijk$ coefficient in the operator product expansion (OPE) also shifts the
two-particle energy. Away from degeneracy, a canonical cubic of order
$c^{-1/2}$ gives an OPE coefficient of that order and a second-order
energy shift of order $c^{-1}$. Near degeneracy, however, these two
effects depend differently on the separation of the unmixed levels.
This allows a bound on energy shifts to constrain extremal couplings while
still permitting enhanced OPE coefficients, which by themselves are not in contradiction with bulk power counting.

Consider two isolated, unit-normalised scalar primaries
$\hO_j$ and $\hO_k$, with exact
conformal dimensions $\Delta_j$ and $\Delta_k$.\footnote{These
include all subleading corrections in the large-$c$ expansion,
such as those arising from $\alpha'$ corrections and bulk loops.
This ensures that corrections to the individual masses of the
constituents are subtracted in the definition of the binding energy.}
If an exact primary $\hO_{jk}$ approaches the
lowest-dimensional scalar double-trace operator constructed from
them as $c\to\infty$, we define its binding energy by
\begin{equation}
    \gamma_{jk}=\Delta_{jk}-\Delta_j-\Delta_k\,,
    \qquad
    E_{jk}^{\rm bind}=-\frac{\gamma_{jk}}{L}\,,
\label{eq:binding-definition}
\end{equation}
where $L$ is the AdS radius. Suppose now that the binding energy in AdS units satisfies the uniform bound $|\gamma_{jk}|=O(c^{-1})$. When the mixing between
single- and double-trace operators remains of order one as
$c\to\infty$, neither of the two exact primaries approaches the
double-trace operator. In this case, we assume instead that
$|\Delta_\alpha-\Delta_j-\Delta_k|=O(c^{-1})$ for each exact primary
$\hO_\alpha$ whose double-trace admixture remains
nonzero in the large-$c$ limit. As we show in section~\ref{sec:energy}, for an
isolated extremal arrangement this assumption is sufficient to
establish the vanishing of the leading extremal cubic coupling,
while being weaker than the usual large-$c$ scaling requirement
on OPE coefficients.

The paper is organised as follows. Section~\ref{sec:mixing} develops
the bulk mixing problem and its resonant power counting. In section~\ref{sec:factorization}, we relate the large-$c$ behaviour of
the correlators to operator mixing and show that generalised factorisation
of a single mixed four-point function implies the vanishing of the leading
extremal cubic coupling. Section~\ref{sec:energy} derives the implications of binding-energy bounds and examines their possible physical interpretation. Finally, section~\ref{sec:examples} briefly discusses examples from string compactifications, including a few remarks on DGKT.\\

\noindent \textbf{Note:} \emph{While this work was in preparation, ref.~\cite{Mouland:2026epb}
appeared, which also revisits the constraint proposed in
ref.~\cite{Bobev:2025yxp}. Its analysis overlaps with parts of
sections~\ref{sec:mixing} and~\ref{sec:factorization}, in particular
the resummation of resonant contributions and the resulting order-one
mixing at exact extremality, and our results agree where they overlap.
Ref.~\cite{Mouland:2026epb} concludes that nonvanishing extremal
couplings are compatible with large-$c$ factorisation, whereas the perspective taken here is to emphasise which additional assumptions imply their vanishing.}

\section{Bulk mixing and the correction scale}
\label{sec:mixing}

\begin{figure}[htbp]
 \centering
 \input{figures/bulk-counting}
 \caption{Powers of $c$ associated with bulk propagators and interaction
 vertices before and after canonical normalisation.}
 \label{fig:bulk-counting}
\end{figure}
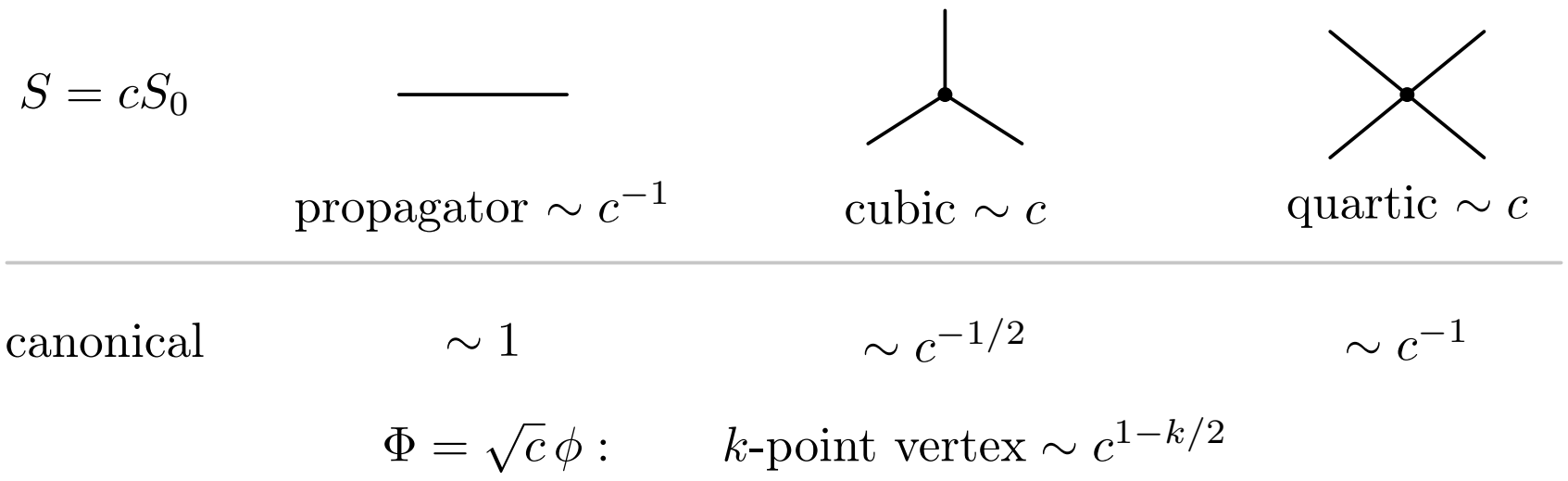

Following ref.~\cite{Bobev:2025yxp}, we consider the scalar sector of
a weakly coupled effective field theory (EFT) around an AdS vacuum. We set
the AdS radius to one and work in a regime in which the masses and
couplings in AdS units remain bounded as $c\to\infty$. Up to cubic
order, the Euclidean action takes the form
\begin{equation}
\begin{aligned}
 S_E=c \int \dd^{d+1}X\sqrt g\,\bigg[
 &\frac12\sum_i\left(\partial_\mu\phi_i\partial^\mu\phi_i
                  +m_i^2\phi_i^2\right)\\
 &+\sum_{i,j,k}\left(\frac1{3!}c_{ijk}\phi_i\phi_j\phi_k
 +\frac12 d_{ijk}\phi_i\partial_\mu\phi_j\partial^\mu\phi_k
 \right)+\cdots\bigg]\,,
\end{aligned}
\label{eq:action}
\end{equation}
where the sums run over all species, $c_{ijk}=c_{(ijk)}$ and
$d_{ijk}=d_{i(jk)}$. Integrating by parts and using the linearised
equations of motion gives the on-shell cubic coupling
\begin{equation}
 c'_{ijk}=c_{ijk}+\frac12\Big[
 (m_i^2-m_j^2-m_k^2)d_{ijk}+\text{cyclic permutations}\Big]\,.
 \label{eq:onshell}
\end{equation}
A field redefinition that removes the derivative interactions also generates
quartic interactions and boundary terms, which must be retained in
computing the corresponding observables. In terms of the canonically normalised fields $\Phi_i=\sqrt c\,\phi_i$,
the cubic coupling is $c'_{ijk}/\sqrt c$. More generally, an
$n$-point vertex carries a factor $c^{1-n/2}$, so a connected bulk
diagram with $n$ external legs and $\ell$ loops takes the form
\begin{equation}
 \mathcal A_n^{(\ell)}=c^{1-n/2-\ell}
 F_n^{(\ell)}(\{m_i^2\},\{c'_{ijk}\},\ldots)\,.
 \label{eq:loop-counting}
\end{equation}
The same counting follows directly from eq.~\eqref{eq:action},
where each vertex carries a factor of $c$ and each propagator a
factor of $1/c$ (figure~\ref{fig:bulk-counting}). The question is
whether the coefficients of this expansion remain bounded when we
extract the dimensions and OPE coefficients of nearly degenerate
operators.

To study the mixing, we first consider the quadratic part of the
bulk action at a given value of $c$. The masses in this action
can already include subleading corrections, for instance from
$\alpha'$ effects. We write
\begin{equation}
 m_i^2=\Delta_i^{\diag}(\Delta_i^{\diag}-d)\,,
 \qquad \Delta_i^{\diag}(c)=\Delta_i^{(0)}+o(1)\,.
 \label{eq:quadratic-dimensions}
\end{equation}
We also absorb regular self-energy corrections into the masses,
keeping the mixing between nearly degenerate operators explicit.
Consequently, $\Delta_i^{\diag}$ need not coincide with an exact
conformal dimension of the interacting theory.

We call the boundary operators dual to the one- and two-particle
states of this quadratic theory the \emph{reference operators}.
For a canonically normalised scalar $\Phi_i$, the single-particle
reference operator is obtained from the usual boundary limit,
\begin{equation}
 \mathcal O_i^{(1)}(x)=\mathcal N_i\lim_{u\to0}
 u^{-\Delta_i^{\diag}}\Phi_i(u,x)\,,
 \qquad
 \big\langle\mathcal O_i^{(1)}(x)\mathcal O_j^{(1)}(0)\big\rangle_{\rm free}
 =\frac{\delta_{ij}}{|x|^{2\Delta_i^{\diag}}}\,.
 \label{eq:extrapolate}
\end{equation}
Here $u$ is the Poincar\'e radial coordinate and $\mathcal N_i$
fixes the normalisation. In eq.~\eqref{eq:extrapolate}, $\Phi_i$
obeys the linearised bulk equation of motion, even at finite $c$. The lowest scalar two-particle reference operator is the
normalised product
\begin{equation}
 \mathcal O_{jk}^{(2)}=
 \frac{:\!\mathcal O_j^{(1)}\mathcal O_k^{(1)}\!:}{\sqrt{s_{jk}}}\,,
 \qquad s_{jk}=1+\delta_{jk}\,.
 \label{eq:double-trace}
\end{equation}
It is dual to two particles in the lowest modes of $\Phi_j$ and
$\Phi_k$ in global AdS and has dimension
$\Delta_j^{\diag}+\Delta_k^{\diag}$ in the quadratic theory.
At $c=\infty$ the holographic dictionary identifies
$\mathcal O_i^{(1)}$ and $\mathcal O_{jk}^{(2)}$ with single- and
double-trace operators of the dual CFT, respectively. We discuss
this identification at finite $c$ in section~\ref{sec:factorization}. We use the reference operators as an orthonormal basis for treating
the bulk interactions perturbatively. We keep the same notation
for these operators in perturbation theory, before diagonalising
their mixing. The superscripts $(1)$ and $(2)$ thus specify the
particle content in the quadratic theory. In the interacting theory, particle number is generally not conserved, and these reference operators need not have definite conformal dimensions.

For an extremal arrangement,
$\Delta_i^{(0)}=\Delta_j^{(0)}+\Delta_k^{(0)}$, the two reference
operators are degenerate at leading order. If they have the same
quantum numbers, a cubic interaction of order $1/\sqrt c$ can
then give rise to mixing of order one.
The exact conformal primaries $\hO_\alpha$ are obtained by
diagonalising the dilatation operator $D$ in the sector of interest,
\begin{equation}
 D\hO_\alpha=\Delta_\alpha\hO_\alpha\,,
 \qquad
 \big\langle\hO_\alpha(x)\hO_\beta(0)\big\rangle
 =\frac{\delta_{\alpha\beta}}{|x|^{2\Delta_\alpha}}\,.
 \label{eq:exact-primary-definition}
\end{equation}
We write $\hO_i$ or $\hO_{jk}$ whenever an exact
primary approaches $\mathcal O_i^{(1)}$ or $\mathcal O_{jk}^{(2)}$,
respectively, as $c\to\infty$. Away from extremality, the tree-level Witten diagram gives the OPE
coefficient of three isolated, unit-normalised primaries,
\begin{equation}
 C^{\rm tree}_{ijk}=\frac{c'_{ijk}}{\sqrt c}\,
 A_{\Delta_i^{\diag}\Delta_j\Delta_k}\,,
 \label{eq:tree-OPE}
\end{equation}
where $A$ is the kinematic factor obtained from the Witten diagram,
including the normalisation of the external legs. Rescaling each
operator by $1/\sqrt c$, as in ref.~\cite{Bobev:2025yxp}, gives
the corresponding three-point coefficient
\begin{equation}
 \widetilde C_{ijk}=c^{-3/2}C_{ijk}\,.
 \label{eq:normalizations}
\end{equation}
In this convention the two-point function is of order $1/c$ and
a generic three-point function is of order $1/c^2$, in agreement
with the bulk counting of figure~\ref{fig:bulk-counting}. At extremality, the factor $A$ has a pole at
$\Delta_i^{\diag}=\Delta_j+\Delta_k$. To understand its origin,
we now study the mixing of the two operators that become degenerate~\cite{Minahan:2014usa}.
 For simplicity, let us consider the case where the two light operators are identical ($k=j$) and take $\hO_j$ to be an isolated
primary of exact dimension $\Delta_j$. We include all corrections
to the mass of $\Phi_j$ in the quadratic action, so that
$\Delta_j^{\diag}=\Delta_j$. The two-particle threshold in AdS
units is then $2\Delta_j$. We consider the case in which
$\mathcal O_i^{(1)}$ and $\mathcal O_{jj}^{(2)}$ have the same
quantum numbers and all other primaries that can mix with them
are separated by a gap of order one. We write
\begin{equation}
 \Delta_i^{(0)}=2\Delta_j^{(0)}\,,
 \qquad
 \epsilon(c)\equiv\Delta_i^{\diag}(c)-2\Delta_j(c)\,.
 \label{eq:epsilon-definition}
\end{equation}
When the leading correction to the extremal relation is a power of
$c$, we parametrise it as
\begin{equation}
 \epsilon(c)=\epsilon_0c^{-\gamma}+o(c^{-\gamma})\,,
 \qquad \epsilon_0\ne0\,,\qquad \gamma>0\,.
 \label{eq:epsilon-scaling}
\end{equation}
For instance, corrections $\delta \Delta_i=\mu_i c^{-\gamma}$ and $\delta \Delta_j=\mu_j c^{-\gamma}$
to the two dimensions give $\epsilon_0=\mu_i-2\mu_j$. If this
combination vanishes, $\gamma$ is determined by the first correction
that survives in the difference. Since corrections can arise already
at string tree level, $\gamma$ can be smaller than one, as we will see in explicit examples.

Including the effects of the other, non-degenerate operators
perturbatively, the dilatation matrix in the reference basis
$(\mathcal O_i^{(1)},\mathcal O_{jj}^{(2)})$ takes the form
\begin{equation}
 D=2\Delta_j\,\mathbf 1+D_{\rm rel}\,,
 \qquad D_{\rm rel}=
 \begin{pmatrix}\epsilon&V\\ V^*&\epsilon^{(2)}\end{pmatrix}.
 \label{eq:matrix}
\end{equation}
Subtracting $2\Delta_j$ removes all corrections to the masses of
the individual constituents from the lower diagonal entry.
The remaining contribution $\epsilon^{(2)}$ comes from interactions
between the two particles. Quartic vertices and exchange diagrams,
including graviton exchange, contribute at order $1/c$. We exclude
from $\epsilon^{(2)}$ the exchange of the nearly degenerate mode
of $\Phi_i$, which is already accounted for by $V$. The off-diagonal entry is determined at leading order by the
bulk cubic interaction. Indeed, the vertex
$c'_{ijj}\Phi_i\Phi_j^2/(2\sqrt c)$ couples a single $\Phi_i$
particle to two $\Phi_j$ particles. Evaluating this vertex on the
lowest normalisable modes in global AdS gives
\begin{equation}
 V=\frac{\sqrt2\,g}{\sqrt c}+o(c^{-1/2})\,,
 \qquad g=\mathcal I c'_{ijj}\,,
 \label{eq:mixing-element}
\end{equation}
where $2\mathcal I$ is the overlap of the three normalised modes.
The factor of $\sqrt2$ arises from the two Wick contractions of
the identical fields and the normalisation in
eq.~\eqref{eq:double-trace}. The overlap is finite for the
dimensions of interest and nonzero since the lowest scalar modes
can all be chosen positive. For an explicit calculation of the
mixing at exact extremality using holographic correlators,
see ref.~\cite{Castro:2024cmf}.

We thus have
\begin{equation}
 \mathcal I\to\mathcal I_0\ne0\,,
 \qquad \epsilon^{(2)}=O(c^{-1})\,,
 \qquad z\equiv\epsilon-\epsilon^{(2)}\,.
 \label{eq:diagonal-separation}
\end{equation}
Crucially, it is the full difference $z$ that controls the mixing.\footnote{The perturbative extension of the reference basis is not
unique. For instance, a rotation by an angle $\theta=B/\sqrt c$,
with $B$ bounded as $z\to0$, changes the off-diagonal entry to
$V'=V\cos(2\theta)+\frac{z}{2}\sin(2\theta)$ and shifts the
diagonal entries by $O(c^{-1})$. Since $z\to0$ at extremality,
the limiting value of $\sqrt c\,V$ is independent of this freedom.}
The two conformal dimensions are (see~\cite{Minahan:2014usa,Korchemsky:2015cyx} for a discussion of level repulsion in CFTs)
\begin{equation}
 \Delta_\pm=2\Delta_j+\frac{\epsilon+\epsilon^{(2)}}2
 \pm\sqrt{\frac{z^2}4+|V|^2}\,,
 \label{eq:levels}
\end{equation}
and the corresponding primaries in this sector are
\begin{equation}
 \hO_\pm=a_\pm\mathcal O_i^{(1)}+b_\pm\mathcal O_{jj}^{(2)}\,,
 \qquad |a_\pm|^2+|b_\pm|^2=1\,.
 \label{eq:mixed-operators}
\end{equation}
For the scalar correlators below we take Hermitian operators and
real mixing coefficients.

When the two light operators in the extremal arrangement are distinct $(j \neq k)$, the same procedure can be repeated. Their
individual mass corrections can be included in $\Delta_j$ and $\Delta_k$. The
corresponding expressions for either identical or distinct
constituents are
\begin{equation}
 \begin{aligned}
 \Delta_{\rm th}&=\Delta_j+\Delta_k\,,
 &\epsilon_{i|jk}&=\Delta_i^{\diag}-\Delta_{\rm th}\,,\\
 z_{i|jk}&=\epsilon_{i|jk}-\epsilon_{jk}^{(2)}\,,
 &V_{i|jk}&=\frac{\mathcal J_{ijk}c'_{ijk}}{\sqrt{c\,s_{jk}}}
 +o(c^{-1/2})\,,
 \end{aligned}
 \label{eq:distinct-mixing}
\end{equation}
where the vertical bar in $i|jk$ separates the one- and two-particle states and $\mathcal J_{ijk}$ denotes the cubic overlap, with
$\mathcal J_{ijj}=2\mathcal I$. Its limiting value is precisely
the kinematic coefficient $\hat a$ of ref.~\cite{Bobev:2025yxp},
upon relabelling the heaviest field as $\Phi_i$.\footnote{Suppressing the superscripts $(0)$, the lowest
Klein--Gordon normalised scalar modes in global AdS are
$u_\Delta=N_\Delta e^{-i\Delta t}(1+r^2)^{-\Delta/2}$,
with $N_\Delta^2=\Gamma(\Delta)/
[2\pi^{d/2}\Gamma(\Delta+1-d/2)]$.
At extremality, their cubic overlap is therefore
$\mathcal J_{ijk,0}=\mathrm{Vol}(S^{d-1})N_iN_jN_k
\int_0^\infty dr\,r^{d-1}(1+r^2)^{-\Delta_i}
=\hat a$, for $\Delta_i>d/2$.}
We recover this coefficient from the pole of the three-point
Witten diagram in section~\ref{sec:factorization}.

From the above equations, one can see that the mixing will be qualitatively different depending on whether $V$ or $z$ approach zero quicker at large $c$.
If $g\to g_0\ne0$, the off-diagonal matrix element is of order $c^{-1/2}$, so the threshold between the two regimes is at $\gamma=\frac{1}{2}$. For this reason, we introduce the following two cases.

\subsection{Case~I: perturbative mixing ($\gamma < \frac{1}{2}$)}
\label{sec:case1}

Suppose first that $|V/z|\to0$. For $g_0\ne0$ and the power law
in eq.~\eqref{eq:epsilon-scaling}, this corresponds to
$0<\gamma<1/2$. Since the mixing vanishes as $c\to\infty$, we can equivalently
label the exact primaries $\hO_\pm$ by their
large-$c$ limits. We denote by $\hO_i$ and
$\hO_{jj}$ the primaries approaching
$\mathcal O_i^{(1)}$ and $\mathcal O_{jj}^{(2)}$, respectively.
For $z>0$ these correspond to $\hO_+$ and
$\hO_-$, respectively, while for $z<0$
the identification is reversed. Expanding
eq.~\eqref{eq:levels} gives
\begin{align}
 \Delta_i-2\Delta_j
 &=\epsilon+\frac{|V|^2}{z}
 +O\!\left(\frac{|V|^4}{|z|^3}\right),\nonumber\\
 \gamma_{jj}=\Delta_{jj}-2\Delta_j
 &=\epsilon^{(2)}-\frac{|V|^2}{z}
 +O\!\left(\frac{|V|^4}{|z|^3}\right),\nonumber\\
 b_i&=\frac{V^*}{z}+O\!\left(\left|\frac{V}{z}\right|^3\right),
 \label{eq:weak}
\end{align}
where $b_i$ is the coefficient of $\mathcal O_{jj}^{(2)}$ in
$\hO_i$ and we choose $a_i$ real and positive. Mixing lowers
the two-particle dimension for $z>0$ and raises it for
$z<0$~\cite{Fitzpatrick:2010zm}.

For $g_0\ne0$, the expansion parameter and the leading correction
to $\Delta_i^{\diag}$ scale as
\begin{equation}
 \left|\frac Vz\right|^2\sim\frac1{c|z|^2}\ll1\,,
 \qquad
 \Delta_i-\Delta_i^{\diag}\simeq\frac{|V|^2}{z}
 \sim\frac1{cz}\,.
 \label{eq:resonant-expansion}
\end{equation}
In particular, for $|z|\sim c^{-\gamma}$,
\begin{equation}
 |b_i|\sim c^{-1/2+\gamma}\,,
 \qquad |\gamma_{jj}-\epsilon^{(2)}|\sim c^{-1+\gamma}\,.
\end{equation}
Since $\gamma<1/2$, the two-particle admixture $b_i$ still
vanishes as $c\to\infty$, so that $\hO_i$
approaches $\mathcal O_i^{(1)}$. However, the near-degeneracy
enhances both the mixing coefficient $|b_i|$ and the shift
$|\Delta_{jj}-2\Delta_j|$ by a factor of $c^\gamma$ relative
to their usual scalings of $c^{-1/2}$ and $c^{-1}$, respectively.
The perturbative scaling of the double-trace admixture and the
threshold at $\gamma=1/2$ were previously identified in
ref.~\cite{Aggarwal:2026hkw} by matching
the large-$c$ scaling of the three-point function (their eq.~(19)).
The resummation when the mixing becomes order one was also carried
out in ref.~\cite{Mouland:2026epb}. Here we further study its
consequences for mixed four-point functions of the exact primaries
and for binding energies.

\begin{figure}[htbp]
 \centering
 \input{figures/cubic-resonance}
 \caption{Contributions to the three-point function of $\hO_i$.
 Solid and dashed lines denote $\phi_i$ and $\phi_j$, respectively.
 The circles represent the AdS boundary. Orange vertices denote
 extremal $ijj$ couplings. Each blue segment contributes one factor
 of $b_i$ in eq.~\eqref{eq:cubic-resonant-scaling}.}
 \label{fig:cubic-resonance}
\end{figure}
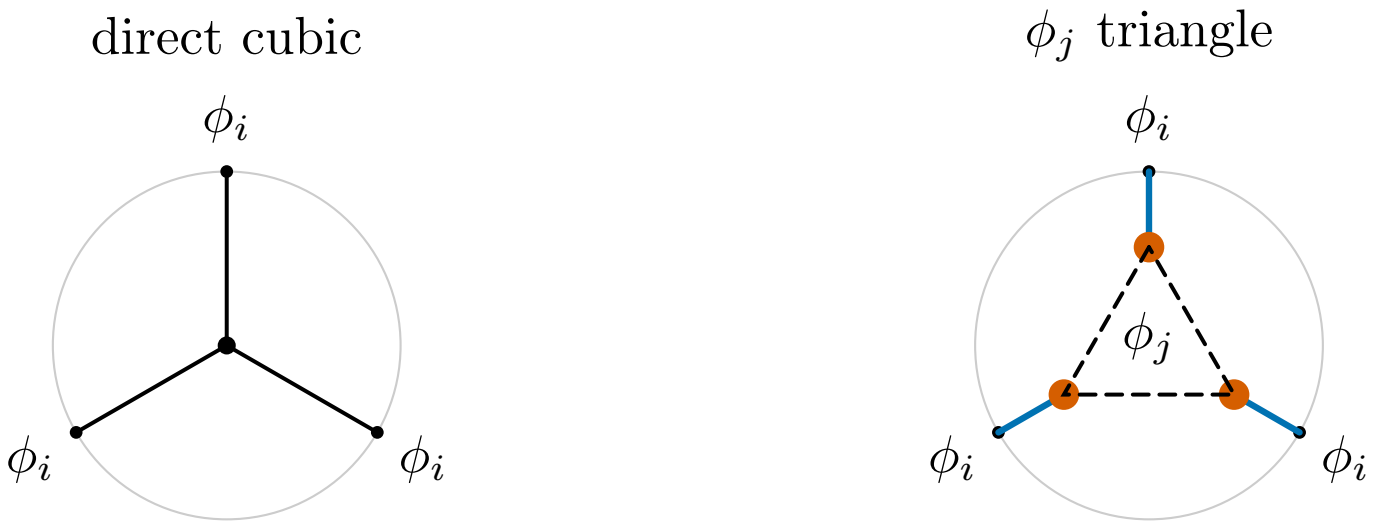

To see how this affects correlators, consider first the three-point
function of $\hO_i$. Taking the two-particle component of
each insertion gives a contribution proportional to $b_i^3$, since
the three-point function of $:\!(\mathcal O_j^{(1)})^2\!:/\sqrt2$
is nonzero already in the generalised free theory. This is the
enhanced part of the one-loop triangle in
figure~\ref{fig:cubic-resonance}. For nonzero limiting $ijj$ and
$iii$ couplings, the triangle and the direct cubic diagram scale as
\begin{equation}
 |\mathcal A_{iii}^{\rm triangle}|\sim |b_i|^3
 \sim\frac1{c^{3/2}|z|^3}\,,
 \qquad |\mathcal A_{iii}^{\rm tree}|\sim c^{-1/2}\,.
 \label{eq:cubic-resonant-scaling}
\end{equation}
It follows that
\begin{equation}
 \left|\frac{\mathcal A_{iii}^{\rm triangle}}
 {\mathcal A_{iii}^{\rm tree}}\right|
 \sim\frac1{c|z|^3}\gg1\qquad
 \text{for}\qquad \frac13<\gamma<\frac12\,.
 \label{eq:cubic-resonant-enhancement}
\end{equation}
In this range the one-loop contribution dominates the tree diagram
even though the mixing remains perturbative. For $j\ne k$ the
analogous Wick contraction vanishes, since three copies of
$\mathcal O_{jk}^{(2)}$ contain an odd number of each field.

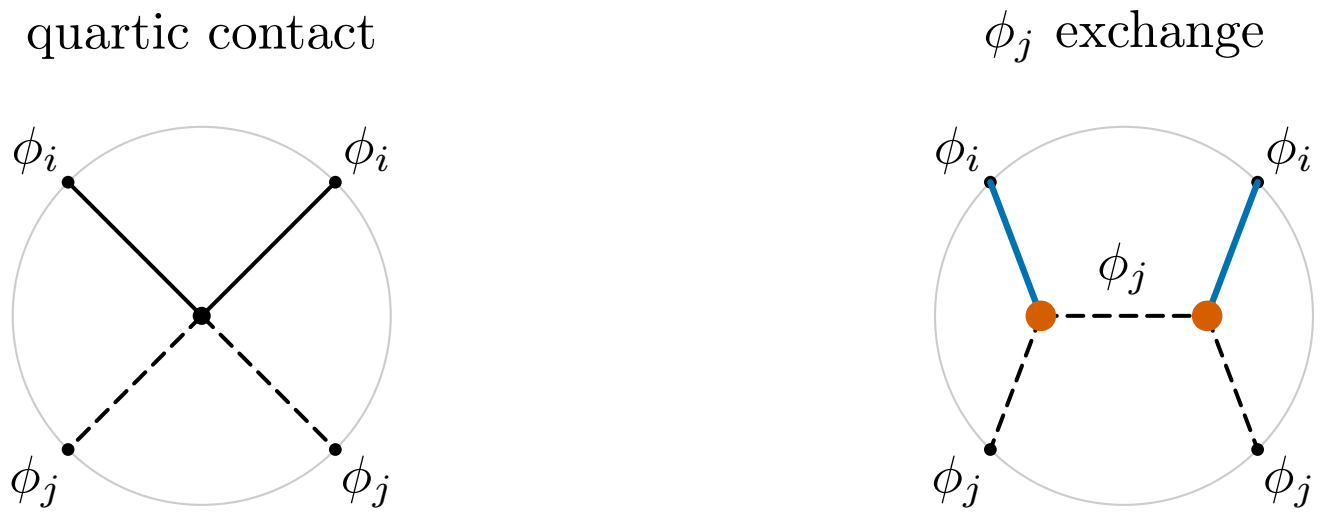
\begin{figure}[htbp]
 \centering
 \input{figures/quartic-resonance}
 \caption{Contact and exchange contributions to the connected
 four-point function in eq.~\eqref{eq:resonant-four-point}.
 The colours follow figure~\ref{fig:cubic-resonance}. Including the
 interchange of the two external $\phi_j$ insertions gives $W_{jj;j}$.}
 \label{fig:quartic-resonance}
\end{figure}

A similar enhancement occurs already at tree level in the connected
four-point function of two $\hO_i$ and two $\hO_j$.
Taking the two-particle component of both $\hO_i$ insertions
gives the exchange contribution in figure~\ref{fig:quartic-resonance}.
At generic separated points, using the leading free contractions
as in section~\ref{sec:factorization}, we obtain
\begin{align}
 \mathcal G_{iijj}^{\conn,\mathrm{contact}}&=O(c^{-1})\,,\nonumber\\
 \mathcal G_{iijj}^{\conn,\mathrm{res}}
 &=b_i^2[W_{jj;j}+o(1)]\sim\frac1{c|z|^2}\,,
 \label{eq:resonant-four-point}
\end{align}
where $W_{jj;j}$ is the sum of connected Wick contractions given in
eq.~\eqref{eq:mixed}. The two inverse powers of $z$ come entirely from the external insertions, since the exchanged $\phi_j$ propagator is regular. 
In both examples the bulk diagram and the Wick contractions of the
two-particle components describe the same contribution.

\FloatBarrier
\subsection{Case~II: order-one mixing ($\gamma \geq \frac{1}{2}$)}
\label{sec:case2}

\begin{figure}[htbp]
 \centering
 \input{figures/resonant-bubbles}
 \caption{Resummation of the resonant contributions to the
bulk two-point function. Solid and dashed lines denote
the unmixed propagators of $\Phi_i$ and $\Phi_j$,
respectively. Each bubble represents a self-energy
insertion $\Sigma_i$ arising from the intermediate
two-particle state $\Phi_j\Phi_j$. Orange vertices
denote the extremal cubic coupling.}
 \label{fig:resonant-bubbles}
\end{figure}
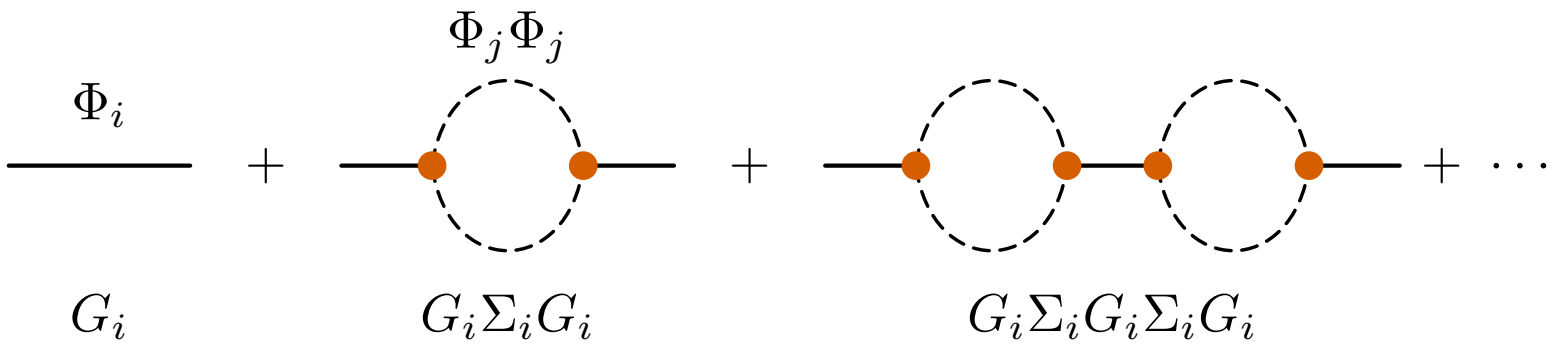

Consider now $|z|\lesssim|V|$ with $V\ne0$, which (for $g_0\ne0$)
occurs when $\gamma\geq1/2$ or $\epsilon=0$. For $z\ne0$ the
expansion of the dimensions in Case~I is controlled by
\begin{equation}
 r\equiv\frac{|V|^2}{|z|^2}\sim\frac1{c|z|^2}
 \qquad (g_0\ne0)\,.
 \label{eq:bubble-parameter}
\end{equation}
Since $r$ no longer tends to zero, increasing $c$ does not suppress
successive terms in this expansion. In the bulk we must resum the
bubble diagrams of figure~\ref{fig:resonant-bubbles} to determine
the poles of the two-point function.
To see the equivalence with diagonalising eq.~\eqref{eq:matrix},
recall that the bulk Hamiltonian in global AdS is
identified with the dilatation operator $D$ in units
of the AdS radius. We therefore introduce the resolvent
$G(\Delta)=(\Delta\mathbf 1-D)^{-1}$, whose poles
correspond to the physical conformal dimensions.
Restricting to the two-state sector, we find
\begin{equation}
 G^{-1}(\Delta)=\Delta\mathbf 1-D
 =\begin{pmatrix}
 \Delta-2\Delta_j-\epsilon&-V\\
 -V^*&\Delta-2\Delta_j-\epsilon^{(2)}
 \end{pmatrix}.
 \label{eq:bulk-resolvent}
\end{equation}
Inverting this matrix gives precisely the resummed propagator
\begin{equation}
 G_{ii}(\Delta)=\frac1{\Delta-2\Delta_j-\epsilon-\Sigma_i(\Delta)}\,,
 \qquad
 \Sigma_i(\Delta)=\frac{|V|^2}{\Delta-2\Delta_j-\epsilon^{(2)}}\,.
 \label{eq:resummation}
\end{equation}
Its poles are the two dimensions $\Delta_\pm$ in eq.~\eqref{eq:levels},
including at $z=0$. The bulk field $\Phi_i$ couples to both primaries.

The squared coefficients of the two-particle reference operator are
\begin{equation}
 p_\pm\equiv|b_\pm|^2
 =\frac12\left(1\mp\frac{z}{\sqrt{z^2+4|V|^2}}\right).
 \label{eq:pair-weights}
\end{equation}
In Case~II both remain bounded away from zero and one. Hence neither
primary approaches either reference operator in the large-$c$ limit;
in particular, no exact primary describes a single-particle excitation
of $\Phi_i$, whose one-particle state instead oscillates into the
two-particle state over a time of order $|V|^{-1}$, i.e.\ $\sqrt{c}$
for $g_0\ne0$. For $g_0\ne0$ and $\gamma=1/2$, the limiting
fractions depend on the relative size of $\epsilon_0$ and $g_0$, while 
for $\gamma>1/2$ or $\epsilon=0$ both tend to $1/2$. The splitting
of the two dimensions is
\begin{equation}
 \Delta_+-\Delta_-=\sqrt{z^2+4|V|^2}\,.
 \label{eq:physical-gap}
\end{equation}
In particular, if both diagonal corrections are of order $1/c$
and $g_0\ne0$, the leading shifts are
\begin{equation}
 \Delta_\pm-2\Delta_j=\pm\sqrt2\,|g_0|c^{-1/2}+o(c^{-1/2})\,.
\end{equation}
The order-$c^{-1/2}$ splitting at exact extremality was also found
in ref.~\cite{Mouland:2026epb}.
In either regime the mixing satisfies
\begin{equation}
|a_+ b_+| = |a_- b_-|
= \frac{|V|}{\Delta_+ - \Delta_-}
\leq \frac{1}{2}\,.
\label{eq:uniform-mixing}
\end{equation}
The enhancement by $1/|z|$ found in Case~I therefore saturates
when $|z|$ becomes comparable to $|V|$.

We can now answer the following question: how can a one-loop correction of order $1/c$ give rise to shifts of order $1/\sqrt{c}$ in the conformal dimensions? For simplicity,
set $\epsilon=\epsilon^{(2)}=0$ and write $x=\Delta-2\Delta_j$.
From eq.~\eqref{eq:resummation} we find
\begin{equation}
G_{ii}(\Delta)=\frac{x}{x^2-|V|^2}
=\frac{1}{x}\left(1-\frac{|V|^2}{x^2}\right)^{-1}.
\label{eq:resonant-cancellation}
\end{equation}
At fixed nonzero $x$, the first correction is $|V|^2/x^3=O(c^{-1})$,
as expected from bulk loop counting. Near the poles, however,
the expansion parameter $|V|^2/x^2$ becomes of order one and
all bubble diagrams contribute at the same order. The resummed
propagator has poles at $x=\pm|V|$, corresponding to shifts of
order $1/\sqrt{c}$ for a nonzero leading extremal coupling. We have thus seen that near-degeneracy can lead to parametrically
enhanced corrections to the conformal dimensions, consistently
with ordinary bulk loop counting. In the following sections we
examine which assumptions on the OPE coefficients or conformal
dimensions of the exact primaries would imply the vanishing
of the leading extremal coupling $c_{ijk}^{\prime(0)}$.

An important distinction between the two regimes concerns
the bulk EFT data required to predict the leading energy
shifts. For a nonzero leading extremal cubic coupling,
the shift in Case~I is proportional to $|V|^2/z$ and
therefore depends on the first correction to the extremal
relation, which may arise, for instance, from $\alpha'$
effects. Neglecting such corrections could incorrectly
place the system in Case~II. In Case~II, by contrast,
the leading classical action alone determines the splitting
provided both diagonal corrections are subleading to
$|V|$. This is the case, in particular, when the first
corrections to the masses arise at order $1/c$.

\FloatBarrier

\section{Large-$c$ factorisation and extremal couplings}
\label{sec:factorization}

\subsection{Extremal OPE coefficients from operator mixing}
\label{sec:factorization-definitions}

The bulk calculation in section~\ref{sec:mixing} determines the
mixed dimensions without having to identify the reference operators
with particular traces in the dual CFT. To extract OPE coefficients
we also need to know how their correlators scale with $c$.

In ref.~\cite{Bobev:2025yxp} (see also \cite{Aprile:2018efk,Aprile:2019rep,Aprile:2020uxk,Bobev:2025gzu}) the single-particle operator was
defined by orthogonality to all multi-trace operators. Here, we
defined $\mathcal O_i^{(1)}$ by its particle content in the
quadratic bulk theory. The two prescriptions need not coincide
at finite $c$. In particular, we do not impose orthogonality to
all multi-trace operators when defining $\mathcal O_i^{(1)}$. Nevertheless, the reference operators obey the usual single- and double-trace counting. Indeed, once the resonant mixing between $\mathcal{O}^{(1)}_i$ and
$\mathcal{O}^{(2)}_{jk}$ is accounted for by diagonalising $D$, applying
the bulk power counting of eq.~\eqref{eq:loop-counting} to the single-particle
reference operators gives, at fixed separated points,
\begin{equation}
\left\langle
\mathcal O_{i_1}^{(1)}(x_1)\cdots
\mathcal O_{i_n}^{(1)}(x_n)
\right\rangle_{\rm conn}
=O(c^{1-n/2})\,,\qquad n\geq3\,.
\label{eq:fixed}
\end{equation}
For the two-particle reference operators, the leading Wick
contractions follow from eq.~\eqref{eq:double-trace}. In particular, at unit
separations,
\begin{equation}
\left\langle
\mathcal O_j^{(1)}\mathcal O_k^{(1)}
\mathcal O_{jk}^{(2)}
\right\rangle
=\sqrt{s_{jk}}+o(1)\,.
\end{equation}
These scalings are compatible with subleading differences
between the reference operators and the single- and
double-trace operators of the CFT. At $c=\infty$, the reference operators $\mathcal O_i^{(1)}$
and $\mathcal O_{jk}^{(2)}$ are identified with single- and
double-trace operators, respectively. Our argument does not
require an independent definition of trace number at finite
$c$. Instead, we work directly with the reference operators,
whose correlators can be estimated using bulk power counting.\footnote{For instance, adding $B\,\mathcal O_{jk}^{(2)}/\sqrt c$
to $\mathcal O_i^{(1)}$, with $B$ bounded near degeneracy,
preserves large-$c$ counting but can change the leading
three-point coefficient.} Furthermore, we take contributions from outside the nearly degenerate sector to obey ordinary large-$c$ counting uniformly as
$z\to0$.

Consider now an exact primary in the sector $i\leftrightarrow jk$,
\begin{equation}
 \hO_\alpha=a_\alpha\mathcal O_i^{(1)}
 +b_\alpha\mathcal O_{jk}^{(2)}\,,
 \qquad |a_\alpha|^2+|b_\alpha|^2=1\,.
 \label{eq:operators}
\end{equation}
We take $\alpha=i$ in Case~I and $\alpha=+$ or $-$ in Case~II.
The coefficient $b_\alpha$ is fixed by diagonalising $D$.
As we saw in section~\ref{sec:mixing}, the near degeneracy can
enhance $b_\alpha$ well beyond $O(c^{-1/2})$, even to order one. At unit separations, the three-point function of
$\hO_\alpha$ and the two isolated light
primaries $\hO_j,\hO_k$
equals their OPE coefficient $C_{\alpha,jk}$.
By eq.~\eqref{eq:fixed}, the single-particle contribution
is $O(c^{-1/2})$, whereas the Wick contractions of the
two-particle component give $\sqrt{s_{jk}}$ at $c=\infty$~\cite[eq.~(2.10)]{DHoker:1999jke}.
Thus
\begin{equation}
C_{\alpha,jk}
=\big[\sqrt{s_{jk}}+o(1)\big]b_\alpha+O(c^{-1/2})\,.
\label{eq:pair-OPE-overlap}
\end{equation}
Whenever $|b_\alpha|\gg c^{-1/2}$, the OPE coefficient
is therefore dominated by the two-particle admixture
and becomes of order one in Case~II. To see explicitly why this enhancement is compatible with
bulk power counting, we can invert the mixing relation to obtain
\begin{equation}
\langle\mathcal O_i^{(1)}\hO_j
\hO_k\rangle
=a_+C_{+,jk}+a_-C_{-,jk}=O(c^{-1/2})\,,
\end{equation}
where the enhanced contributions cancel by orthogonality,
$a_+b_++a_-b_-=0$. Thus ordinary bulk counting is recovered
even when the individual OPE coefficients are of order one.

We can also verify directly in the bulk that the enhancement
of the individual OPE coefficient in
eq.~\eqref{eq:pair-OPE-overlap} reproduces the familiar
extremal pole of the three-point Witten diagram, including
its normalisation. Before resumming the resonant contributions,
the tree-level Witten diagram for the canonically normalised
fields $\Phi_i,\Phi_j,\Phi_k$ gives
\begin{equation}
 \mathcal A^{\rm tree}_{ijk}(x_1,x_2,x_3)
 =-\frac{c'_{ijk}}{\sqrt c}\int_{\rm AdS}\dd^{d+1}X\sqrt g\,
 K_{\Delta_i^{\diag}}(X,x_1)
 K_{\Delta_j}(X,x_2)K_{\Delta_k}(X,x_3).
 \label{eq:witten-integral}
\end{equation}
The bulk-to-boundary propagators $K_\Delta$ are normalised
to give unit boundary two-point functions. At fixed dimensions
away from its poles, the analytically continued integral is
of order one, giving the usual $c^{-1/2}$ scaling. Near
extremality it contains the factor
\begin{equation}
 \epsilon_{i|jk}=\Delta_i^{\diag}-\Delta_j-\Delta_k,\qquad
 \Gamma\!\left(-\frac{\epsilon_{i|jk}}2\right)
 \sim-\frac2{\epsilon_{i|jk}}.
\end{equation}
At unit separations, the integral has residue
$-\mathcal J_{ijk,0}$ in $\epsilon_{i|jk}$.
Thus, in \textbf{Case~I} with a nonzero limiting cubic and
$|\epsilon_{jk}^{(2)}|\ll|\epsilon_{i|jk}|$, we find,
using eq.~\eqref{eq:distinct-mixing},
\begin{equation}
 |C^{\rm enh}_{ijk}|
 \simeq\left|\frac{\mathcal J_{ijk,0}c'_{ijk}}
 {\sqrt c\,\epsilon_{i|jk}}\right|
 \simeq\sqrt{s_{jk}}\left|\frac{V_{i|jk}}{z_{i|jk}}\right|
 \simeq\sqrt{s_{jk}}\,|b_i|\,.
 \label{eq:pole}
\end{equation}
The extremal pole of the Witten diagram thus admits a simple
interpretation as the contribution of the two-particle
admixture to the three-point function, in agreement with
eq.~\eqref{eq:pair-OPE-overlap}. For distinct constituents,
this relation was also obtained independently in
ref.~\cite{Mouland:2026epb}. For $|\epsilon_{i|jk}|\sim c^{-\gamma}$, $0<\gamma<1/2$,
this contribution scales as $c^{-1/2+\gamma}$ and dominates
over the regular $O(c^{-1/2})$ term.

In \textbf{Case~II}, however, the perturbative expression
for the mixing coefficients breaks down. Extrapolating
eq.~\eqref{eq:pole} to $|\epsilon_{i|jk}|\sim c^{-1}$
would spuriously give $C\sim\sqrt c$. Diagonalising the
mixing instead gives $C_{\pm,jk}=O(1)$, with
$|C_{\pm,jk}|^2\to s_{jk}/2$ at maximal mixing.

\subsection{Generalised factorisation and the four-point constraint}

The argument of ref.~\cite{Bobev:2025yxp} relied on large-$c$
factorisation and on anomalous dimensions of order $1/c$, as
expected from bulk loop counting (eq.~(6) of ref.~\cite{Bobev:2025yxp}).
This implicitly assumes that the bulk loop expansion of the
conformal dimensions remains uniform as the extremal arrangement
is approached. As we have seen, and as also emphasised in
ref.~\cite{Mouland:2026epb}, this assumption requires further
justification. In particular, even when the
first bulk loop correction to the propagator is of order $1/c$,
the shifts of its poles can be of order $1/\sqrt c$. In this
regime, the extraction of the extremal three-point coefficient
from the tree-level Witten diagram, as in eq.~(13) of
ref.~\cite{Bobev:2025yxp}, requires a resummation of the
resonant contributions. Once this is taken into account,
the enhancement of the three-point coefficient saturates
and the apparent contradiction with the large-$c$ counting
of single- and multi-trace operators is resolved.

We would now like to make precise which factorisation assumptions
suffice to establish the constraint proposed in
ref.~\cite{Bobev:2025yxp}. In particular, we consider the
possibility that the usual large-$c$ counting extends to a
set of exact conformal primaries comprising the isolated light
operators and one of the eigenoperators $\hO_\alpha$
in the mixing sector. For insertions drawn from this set,
we require
\begin{equation}
 \left|\langle\hO_{i_1}(x_1)\cdots
 \hO_{i_n}(x_n)\rangle_{\conn}\right|
 \leq K_n(x_i)c^{1-n/2},\qquad n\geq3,
 \label{eq:generalized}
\end{equation}
where, at fixed separated points, $K_n(x_i)$ remains bounded
as the dimensions approach degeneracy. We refer to this
requirement as \emph{generalised large-$c$ factorisation}.
The distinction from eq.~\eqref{eq:fixed} lies in the choice
of operators to which factorisation is applied. In particular,
eq.~\eqref{eq:generalized} constitutes an additional assumption,
which does not follow from bulk loop counting alone. Even in
Case~I, the fact that $\hO_i\to\mathcal O_i^{(1)}$ as
$c\to\infty$ does not determine the rate of convergence.

Let us first consider the implications of generalised
factorisation at the level of three-point functions.
When applied to the extremal triplet itself,
eq.~\eqref{eq:generalized} amounts precisely to requiring
$C_{\alpha,jk}=O(c^{-1/2})$, which by eq.~\eqref{eq:pair-OPE-overlap}
is equivalent to $b_\alpha=O(c^{-1/2})$ and, as we show below, implies
the constraint. In this form, however, generalised factorisation assumes
the suppression of the very OPE coefficient one wants to constrain.
It is natural to ask whether the same bound can be inferred
independently from other correlators. A first possibility is to consider the
three-point function of $\hO_\alpha$ with itself.
As we will see, its implications depend on whether the
two light constituents are identical or distinct. At $c=\infty$, stripping off the position dependence, the
relevant Wick contractions give
\begin{equation}
 \begin{array}{c|cc}
 &j\ne k & j=k\\ \hline
 \langle \mathcal O_{jk}^{(2)}
 \mathcal O_{jk}^{(2)}\rangle&1&1\\
 \langle \mathcal O_{jk}^{(2)}
 \mathcal O_j^{(1)}\mathcal O_k^{(1)}\rangle&1&\sqrt2\\
 \langle(\mathcal O_{jk}^{(2)})^3\rangle&0&2\sqrt2
 \end{array}
 \label{eq:wick}
\end{equation}
For distinct species, three copies of the product contain an
odd number of each field, so the last entry in the $j\ne k$
column vanishes. At finite $c$, products of two connected
three-point functions or of a connected four-point function
and a two-point function generically contribute at order $c^{-1}$. For identical constituents, expanding the three insertions
using eq.~\eqref{eq:operators} gives
\begin{equation}
 \langle\hO_\alpha^3\rangle
 =[2\sqrt2+o(1)]b_\alpha^3
 +O(c^{-1/2})+O(b_\alpha/c)
 +O(b_\alpha^2/\sqrt c).
\end{equation}
Requiring this correlator to be of order $c^{-1/2}$ or
smaller therefore implies
\begin{equation}
 b_\alpha=O(c^{-1/6}).
\end{equation}
In \textbf{Case~I}, for a nonzero leading extremal cubic
coupling, this translates into $\gamma\leq1/3$. Interestingly,
this is precisely the threshold encountered in
section~\ref{sec:case1}. Indeed, the contribution proportional
to $b_i^3$ is the CFT counterpart of the resonantly enhanced
one-loop triangle in figure~\ref{fig:cubic-resonance}.
For $\gamma=1/3$, the latter becomes comparable to the
tree-level contribution, assuming a nonzero leading $iii$
coupling, while remaining compatible with generalised
factorisation. For $1/3<\gamma<1/2$, it dominates over the
tree-level diagram and the self-correlator violates
eq.~\eqref{eq:generalized}, even though the mixing remains
perturbative. Thus, the requirement of generalised factorisation for the
self-correlator already places a nontrivial restriction on
the rate at which extremality can be approached in the
presence of a nonzero leading extremal cubic coupling.
It nevertheless allows for a parametrically enhanced
extremal OPE coefficient whenever $0<\gamma\leq1/3$. In \textbf{Case~II}, the order-one admixture of the
two-particle operator necessarily violates this requirement.

We now turn to the more interesting question of whether the
bound on the extremal OPE coefficient follows from imposing
eq.~\eqref{eq:generalized} only for $n\geq4$, leaving the
three-point functions of the exact primaries unconstrained
\emph{a priori}. We will show that, in the isolated mixing
sector considered here, a single connected mixed four-point
function suffices to establish the bound, irrespective of
whether the two light constituents are identical or distinct. Consider the connected four-point function
\begin{equation}
 \mathcal G_{\alpha\alpha jj}^{\conn}
 \equiv\langle\hO_\alpha(x_1)
 \hO_\alpha(x_2)
 \hO_j(x_3)\hO_j(x_4)\rangle_{\conn},
\end{equation}
and define
$G^{(j)}_{mn}=\langle\hO_j(x_m)
\hO_j(x_n)\rangle_{c=\infty}$ and analogously for $k$.
Expanding both $\hO_\alpha$ insertions using
eq.~\eqref{eq:operators} and applying the ordinary large-$c$
counting of eq.~\eqref{eq:fixed} to the reference operators,
we obtain
\begin{align}
 \mathcal G_{\alpha\alpha jj}^{\conn}
 &=O(c^{-1})+O(b_\alpha/\sqrt c)
 +b_\alpha^2[W_{jk;j}(x_m)+o(1)],\nonumber\\
 W_{jj;j}&=2G^{(j)}_{12}
 \left(G^{(j)}_{13}G^{(j)}_{24}
 +G^{(j)}_{14}G^{(j)}_{23}\right),\nonumber\\
 W_{jk;j}&=G^{(k)}_{12}
 \left(G^{(j)}_{13}G^{(j)}_{24}
 +G^{(j)}_{14}G^{(j)}_{23}\right),
 \qquad j\ne k.
 \label{eq:mixed}
\end{align}
The terms proportional to $b_\alpha^2$ arise from Wick
contractions which survive the subtraction of disconnected
products and are nonzero at generic separated points for
both choices of constituents. In particular, if
$|b_\alpha|\gg c^{-1/2}$, these terms dominate over the
remaining contributions in eq.~\eqref{eq:mixed} and violate
the $O(c^{-1})$ bound on the connected four-point function. Combining this observation with
eq.~\eqref{eq:pair-OPE-overlap}, we arrive at the equivalence
\begin{equation}
 \mathcal G_{\alpha\alpha jj}^{\conn}=O(c^{-1})
 \quad\Longleftrightarrow\quad b_\alpha=O(c^{-1/2})
 \quad\Longleftrightarrow\quad C_{\alpha,jk}=O(c^{-1/2}).
 \label{eq:equivalence}
\end{equation}
This equivalence holds in the isolated channel under
consideration, provided the remaining contributions obey
uniform large-$c$ counting and there are no additional
enhanced admixtures. Thus, the usual scaling of the extremal
three-point coefficient can be derived independently from
the factorisation properties of a four-point function.

In \textbf{Case~I}, eq.~\eqref{eq:equivalence} requires
\begin{equation}
 \sqrt c\,V_{i|jk}=O(z_{i|jk}),
\end{equation}
and hence, since $z_{i|jk}\to0$ as $c\to\infty$,
\begin{equation}
 c_{ijk}^{\prime(0)}=0,
\end{equation}
recovering the constraint proposed in
ref.~\cite{Bobev:2025yxp}. Translating
$\sqrt c\,V_{i|jk}=O(z_{i|jk})$ into the stronger bound
$c'_{ijk}=O(\epsilon_{i|jk})$ at the order described by
eq.~\eqref{eq:pole} requires sufficient control over the
remainder in eq.~\eqref{eq:distinct-mixing}. The vanishing of the
leading cubic alone leaves the rate at which $c'_{ijk}$
approaches zero undetermined.

In \textbf{Case~II}, neither $b_+$ nor $b_-$ tends to zero,
so neither exact primary satisfies
eq.~\eqref{eq:generalized}, even if we restrict the requirement
to $n\geq4$. It is worth emphasising that we have only
required generalised factorisation for one of the two exact
primaries in the mixing sector. Requiring both primaries to
factorise would be too restrictive even in the absence of
mixing, since the double-trace primary $\hO_{jk}$
has $C_{jk,jk}\to\sqrt{s_{jk}}$ and an order-one connected
mixed four-point function.

\section{Binding-energy bounds and their relation to OPE coefficients}
\label{sec:energy}

In section~\ref{sec:factorization} we have seen that generalised
large-$c$ factorisation is sufficient to establish the vanishing
of the leading extremal bulk cubic coupling. In fact, this
requirement is considerably stronger, as it also constrains
the rate at which the coupling must vanish as extremality
is approached. It is therefore natural to ask whether the
leading-order constraint can be established under weaker
assumptions. To this end, we exploit the fact that the same mixing
responsible for the enhancement of the extremal OPE coefficient
also induces a shift in the energy of the corresponding
two-particle state. Crucially, these two effects have different
parametric dependences on the separation of the unmixed energy
levels. This suggests that a bound on the binding energy of
two-particle states may constrain extremal bulk couplings
while still allowing for parametrically enhanced OPE
coefficients. In this section, we make this observation precise and show
that a uniform $O(1/c)$ bound on the binding energy in AdS
units, suitably generalised to the regime of order-one mixing,
suffices to recover the constraint proposed in
ref.~\cite{Bobev:2025yxp}. 

\subsection{Case~I: the double-trace anomalous dimension}

In Case~I, we can unambiguously identify the exact primary
$\hO_{jj}$ that approaches $\mathcal O_{jj}^{(2)}$
as $c\to\infty$. We now assume that its anomalous dimension
satisfies
\begin{equation}
 |\gamma_{jj}|=|\Delta_{jj}-2\Delta_j|
 \leq \frac{K_E}{c},
 \label{eq:energy-bound}
\end{equation}
where $K_E$ remains bounded as extremality is approached.
In terms of the binding energy defined in
eq.~\eqref{eq:binding-definition}, this amounts to requiring
$|E^{\rm bind}_{jj}|\leq K_E/(cL)$. While the $1/c$ scaling
is motivated by the strength of ordinary gravitational
interactions, its validity near a resonance is an additional
assumption. Notice that the absolute value constrains both
attractive and repulsive interactions.

To compare this assumption with generalised factorisation,
let $C^{\rm mix}_{ijj}=\sqrt2b_i$ denote the leading
contribution to the OPE coefficient arising from mixing.
Combining eqs.~\eqref{eq:weak} and~\eqref{eq:pair-OPE-overlap},
we obtain
\begin{equation}
 \gamma_{jj}-\epsilon^{(2)}
 \simeq-\frac{|V|^2}{z}
 \simeq-z|b_i|^2
 =-\frac z2|C^{\rm mix}_{ijj}|^2,
 \qquad
 C_{ijj}=C^{\rm mix}_{ijj}+o(b_i)+O(c^{-1/2}).
 \label{eq:energy-OPE}
\end{equation}
Crucially, the squared OPE coefficient enters the anomalous
dimension multiplied by the separation $z$ of the unmixed
levels. Away from degeneracy, $|z|\sim1$, the bound
in eq.~\eqref{eq:energy-bound}, together with
$\epsilon^{(2)}=O(c^{-1})$, implies the usual scaling
$C_{ijj}=O(c^{-1/2})$. Near degeneracy, however, it only
requires $|C_{ijj}|^2=O(1/(c|z|))$. Conversely, generalised
factorisation implies a mixing-induced energy shift of
order $|z|/c$ or smaller. The binding-energy bound is
therefore strictly weaker near extremality. For distinct constituents the argument proceeds identically,
with $C^{\rm mix}_{ijk}=b_i$ and
\begin{equation}
 \gamma_{jk}-\epsilon_{jk}^{(2)}
 \simeq-z_{i|jk}|C^{\rm mix}_{ijk}|^2,
 \qquad \gamma_{jk}=\Delta_{jk}-\Delta_j-\Delta_k,
\end{equation}
provided the binding-energy bound is imposed on the
corresponding two-particle state.

To see why this weaker assumption nevertheless suffices
to establish the vanishing of the leading extremal cubic
coupling, consider the characteristic equation of the
mixing matrix,
\begin{equation}
 |V|^2=(\gamma_{jj}-\epsilon^{(2)})(\gamma_{jj}-\epsilon)
 \quad\Longrightarrow\quad
 c|V|^2=O(|\epsilon|+c^{-1}),
 \label{eq:exactbound}
\end{equation}
where we have used eq.~\eqref{eq:energy-bound} in the last
step. In particular, $\sqrt c\,|V|\to0$ as $\epsilon\to0$. For $|\epsilon|\sim c^{-\gamma}$ with $0<\gamma<1/2$,
we can summarise the implications of the two assumptions as
\begin{equation}
 \begin{array}{c|cc}
 \text{Assumption}&\sqrt c\,|V|&|C_{ijj}|\\ \hline
 |\gamma_{jj}|=O(c^{-1})
 &O(c^{-\gamma/2})&O(c^{-1/2+\gamma/2})\\
 |C_{ijj}|=O(c^{-1/2})
 &O(c^{-\gamma})&O(c^{-1/2})
 \end{array}
 \label{eq:boundcomparison}
\end{equation}
Both assumptions imply $c_{ijj}^{\prime(0)}=0$, although
they constrain the subleading corrections differently.
Strictly speaking, the rates in eq.~\eqref{eq:boundcomparison}
apply to the mixing matrix element. Translating them into
bounds on $c'_{ijj}$ requires control over the subleading
terms in the matching relation~\eqref{eq:distinct-mixing}.

\subsection{Case~II: Bounds on the mixed conformal dimensions}

In Case~II, neither eigenoperator approaches the double-trace
operator, so we can no longer identify a unique anomalous
dimension $\gamma_{jj}$. A natural generalisation of the
binding-energy bound is to require
\begin{equation}
 |\Delta_\pm-2\Delta_j|\leq\frac{K_E}{c},
\end{equation}
since both eigenoperators retain a nonvanishing two-particle
component as $c\to\infty$. The implication for the extremal cubic coupling follows
immediately from the splitting of the two eigenvalues,
\begin{equation}
 2|V|\leq\Delta_+-\Delta_-
 =\sqrt{z^2+4|V|^2}\leq\frac{2K_E}{c}.
\end{equation}
Consequently, $V=O(c^{-1})$ and hence
$c_{ijj}^{\prime(0)}=0$, recovering the same constraint
as in Case~I. Once again, the energy bound is compatible with a violation
of generalised factorisation. For instance, taking
$\epsilon=\epsilon^{(2)}=0$ and $V=v_0/c$ with $v_0\ne0$
gives
\begin{equation}
 \Delta_\pm=2\Delta_j\pm\frac{|v_0|}{c},
\end{equation}
while the mixing remains maximal and the corresponding
OPE coefficients satisfy \mbox{$|C_{\pm,jj}|^2 \to 1$}.

\subsection{Physical interpretation of the binding-energy bound}
\label{sec:cloud}

Binding energies in AdS have been connected to the Weak Gravity
Conjecture (WGC)~\cite{Arkani-Hamed:2006emk} in
refs.~\cite{Aharony:2021mpc,Andriolo:2022hax}, and
ref.~\cite{Orlando:2026jzp} recently linked the self-binding energy of
charged particles to the leading interaction energy of a dilute boson
star. We now ask what a parametrically enhanced binding energy would imply
in our setup, and whether it could signal an instability.

In the spirit of WGC-style arguments and of the boson-star picture of
ref.~\cite{Orlando:2026jzp}, consider a cloud of $1\ll N\ll c$ light
bosons occupying the lowest mode of global AdS$_{d+1}$. Each particle has
energy $\omega_j=\Delta_j/L\sim1/L$, and the cloud extends
over a region of size $L$. Since $c\sim L^{d-1}/G_{d+1}$,
the gravitational interaction energy of a pair is of order
\begin{equation}
 |E_{\rm grav}^{(2)}|
 \sim\frac{G_{d+1}\omega_j^2}{L^{d-2}}
 \sim\frac1{cL}.
\end{equation}
The total gravitational interaction energy is therefore
of order $N^2/(cL)$, which is small compared to the total
energy $M\sim N/L$. Suppose now that $\epsilon>0$, so that the resonant
interaction is attractive. In Case~I, summing the
mixing-induced energy shift over all pairs gives
\begin{equation}
 E_{\rm int}^{(N)}\simeq
 -\frac{|g|^2N(N-1)}{c\epsilon L}.
\end{equation}
Extrapolating this expression, the interaction energy would
become comparable to the total energy at
$N\sim c\epsilon/|g|^2$. A violation of the proposed
binding-energy bound would thus suggest the possibility
of a strongly bound cloud while gravitational interactions
are still parametrically weak.

There is, however, an important effect that we have neglected
in this estimate. The cubic interaction allows two light
particles to combine into a heavier one. In the classical
description, the light field oscillates with frequency
$\omega_j$, so that its square sources the heavy field at
frequency $2\omega_j$. Since $\omega_i-2\omega_j=\epsilon/L$ is small, the latter behaves as a driven harmonic oscillator close to resonance.  To make this more precise, we write
\begin{equation}
 \phi_j\simeq\psi_j(t)\,e^{-i\omega_jt}f_j(r)+{\rm c.c.},\qquad
 \phi_i\simeq\psi_i(t)\,e^{-2i\omega_jt}f_i(r)+{\rm c.c.},
\end{equation}
where $f_j$ and $f_i$ are the radial profiles of the lowest
Klein--Gordon normalised modes, and $\psi_j$ and $\psi_i$ vary
over time scales much longer than $L$. Keeping only the
resonant cubic interaction, and projecting over these modes, we find
\begin{equation}
 iL\dot\psi_j=2g^*\psi_j^*\psi_i,\qquad
 iL\dot\psi_i=\epsilon\,\psi_i+g\,\psi_j^2,\qquad
 |\psi_j|^2+2|\psi_i|^2=\frac Nc.
\end{equation}
Suppose that initially only the light field is excited,
with $\psi_j(0)=A=\sqrt{N/c}$ and $\psi_i(0)=0$. As long as
$|\psi_i|\ll A$, we can approximate $\psi_j(t)\simeq A$ and
obtain
\begin{equation}
 \psi_i(t)\simeq\frac{gA^2}{\epsilon}
 \left(e^{-i\epsilon t/L}-1\right)
 \simeq-igA^2\frac{t}{L},
 \qquad t\ll\frac{L}{|\epsilon|}.
\end{equation}
The amplitude of the heavy field initially grows linearly
with time and would become comparable to that of the light
field after a time $t_{\rm conv}\sim L/(|g|A)$.
This growth is limited by the small difference between
$\omega_i$ and $2\omega_j$, which becomes relevant after
a time $t_\epsilon\sim L/|\epsilon|$. Moreover, gravitational and other non-resonant interactions
shift $\omega_i$ and $2\omega_j$ by generically different
amounts of order $N/(cL)\sim A^2/L$. This adds a detuning of
order $A^2$, which becomes relevant after a time
$t_{\rm grav}\sim L/A^2$. Comparing these three timescales,
\begin{equation}
 t_{\rm conv}\sim\frac{L}{|g|A},\qquad
 t_\epsilon\sim\frac{L}{|\epsilon|},\qquad
 t_{\rm grav}\sim\frac{L}{A^2},
\end{equation}
we see that a substantial fraction of the light particles
can be converted into heavy ones before either effect
becomes important, provided
\begin{equation}
 \frac{|\epsilon|}{|g|}\ll A\ll |g|.
\end{equation}
Interestingly, the existence of a parametrically large
range of amplitudes satisfying this condition requires
precisely $|g|^2/|\epsilon|\gg1$, corresponding to a
violation of the binding-energy bound. In particular,
conversion becomes efficient at $N\sim c\epsilon^2/|g|^2$,
well before the cloud would become strongly bound according
to our naive estimate. At this point, the description in
terms of pairwise interactions between light particles
breaks down.

One may nevertheless wonder whether resonant conversion
could facilitate gravitational collapse. Indeed, the lowest
normal mode of a scalar of conformal dimension $\Delta$
has a radial profile proportional to
$(1+r^2/L^2)^{-\Delta/2}$, so that converting light particles
into heavier ones concentrates energy towards the centre
of AdS. For fixed conformal dimensions, both modes still
extend over a region of size $L$, and this effect alone
is insufficient to induce collapse. Whether further
nonlinear interactions can lead to additional concentration
of energy and eventually to black-hole formation remains
an interesting open question.

\section{Examples from string compactifications}
\label{sec:examples}

The vanishing of extremal cubic couplings is a familiar feature of
maximally supersymmetric compactifications. In particular, in
$\mathrm{AdS}_5\times S^5$, $\mathrm{AdS}_4\times S^7$ and
$\mathrm{AdS}_7\times S^4$, extremal cubic couplings among scalars
dual to half-BPS superconformal primaries vanish throughout the KK
tower~\cite{DHoker:1999jke,DHoker:2000pvz,Duboeuf:2023cth}.
The same phenomenon also occurs with less supersymmetry. In the
holographic dual of the Leigh--Strassler SCFT, the extremal cubic
couplings studied at the lowest KK level vanish and involve only
operators belonging to chiral multiplets and their
conjugates~\cite{Bobev:2025gzu}.

By contrast, top-down examples with nonvanishing extremal cubic couplings were analysed in type IIB string theory and M-theory in refs.~\cite{Chester:2025wti,Chester:2025jxg}. These backgrounds
exhibit no parametric scale separation and fall outside the
assumptions of ref.~\cite{Bobev:2025yxp}, in particular due
to the presence of infinite towers of KK modes at the AdS
scale. However, the mechanism by which operator mixing
resolves the apparent divergence of extremal correlators
does not intrinsically rely on the presence of such towers. It is therefore natural to ask whether a similar mechanism
can operate in scale-separated compactifications. In this
section, we revisit several examples from string theory in
light of our analysis, paying particular attention to the
distinction between the vanishing of extremal cubic couplings
and the additional assumptions required to establish it
on holographic grounds.

\subsection{Freund--Rubin vacua}
\label{ssc:FR}

Freund--Rubin compactifications with axions provide a useful test of
the proposed vanishing of extremal couplings. Consider the
supersymmetric type IIB solution AdS$_5\times T^{1,1}$, supported by
five-form flux and dual to the Klebanov--Witten
theory~\cite{Klebanov:1998hh}. Since $T^{1,1}$ is topologically
$S^2\times S^3$, its nontrivial two-cycle supports axions obtained
by integrating $B_2$ and $C_2$ over it. In the classical spectrum,
each axion $a$ and the breathing mode $\rho$ obey
\begin{equation}
 m_a^2L^2=0,\qquad \Delta_a=4,\qquad
 m_\rho^2L^2=32,\qquad \Delta_\rho=8=2\Delta_a.
\end{equation}
The axion kinetic terms depend on the internal volume, so the breathing mode couples to the axions through them. This is explicit in the consistent truncation of
ref.~\cite{Cassani:2010na}, where the axion kinetic terms
carry a factor $e^{-4u}$  and $u$ has a component
along the breathing mode $4u+v$. Expanding therefore gives a
$\rho(\partial a)^2$ vertex with $d_{\rho aa}\ne0$.
The potential is independent of these axions when the three-form
fluxes vanish, so there is no non-derivative cubic to cancel it.
In the conventions of eq.~\eqref{eq:onshell}, with $L=1$, this yields
$c'_{\rho aa}=16d_{\rho aa}\ne0$ in the extremal $(8,4,4)$ channel.
This example has no parametric scale separation: the internal
curvature radius is of order $L$, and $m_{\rm KK}L=O(1)$.
It therefore challenges a universal vanishing criterion without
establishing a counterexample within the scale-separated class.
Keeping the axions and breathing mode in a consistent truncation
does not change this absence of a KK gap.

However, we expect analogous nonvanishing extremal couplings to arise
in the scale-separated Freund--Rubin vacua of M-theory
announced in ref.~\cite{EGAPS:proof} (see refs.~\cite{Cribiori:2021djm,VanHemelryck:2024bas}
for earlier proposals based on weak $G_2$ manifolds, obtained by lifting
massless type IIA vacua). Although a detailed analysis of the relevant spectrum and interactions remains to be carried out, the mechanism is the same as
in the example above. The universal volume mode of any Freund--Rubin
vacuum has $\Delta = 2d$~\cite{Apers:2026ahu}, while massless
axions obtained by reducing $p$-form potentials ($p \geq 1$) on harmonic
forms have $\Delta = d$ and couple to it through their kinetic terms.
Since shift symmetry forbids a non-derivative cubic coupling,
eq.~\eqref{eq:onshell} then gives $c'_{\rho aa} = d^2 d_{\rho aa} \neq 0$
in the extremal $(2d,d,d)$ channel. If confirmed, these vacua would
provide, to our knowledge, the first violation of the proposed
constraint in a scale-separated construction without localised sources.

\subsection{Implications for DGKT}

Let us now reconsider the implications of our analysis for
supersymmetric DGKT vacua. In the original construction
based on the $T^6/(\mathbb Z_3\times\mathbb Z_3)$ orbifold,
the extremal cubic couplings vanish through a nontrivial
cancellation between derivative and non-derivative
interactions~\cite{Bobev:2025yxp}. For instance, for the
$(10,5,5)$ arrangement one finds
\begin{equation}
 c'_{\phi_0a_ia_j}
 =c_{\phi_0a_ia_j}+25d_{\phi_0a_ia_j}
 =\left(-\frac{100}{3\sqrt{13}}
 +25\frac{4}{3\sqrt{13}}\right)M_{ij}=0,
\end{equation}
where $M_{ij}$ is the axion flavour matrix defined in
ref.~\cite{Bobev:2025yxp}. This result was subsequently generalised to arbitrary
Calabi--Yau orientifolds in ref.~\cite{Revello:2026yla},
where it was shown that all (super-)extremal cubic couplings
vanish if and only if the underlying Calabi--Yau is rigid,
i.e.~$h^{2,1}=0$. In particular, whenever $h^{2,1}>0$,
there exists a nonvanishing extremal coupling of the type
$(6,3,3)$ involving a universal saxion and two identical
massless $C_3$ axions.

Interestingly, DGKT provides a particularly instructive
example of the perturbative mixing regime discussed in
section~\ref{sec:case1}. The perturbative corrections to
the prepotential studied in the mirror-dual description~\cite{Plauschinn:2022ztd} shift the conformal
dimensions of the K\"ahler sector at order $\mathcal V^{-1}$,
where $\mathcal V$ denotes the internal volume in string
units, while leaving the massless axions unaffected.
In the standard DGKT large-flux limit, in which the $F_4$ flux quanta
scale uniformly as $e_i = \bar e\,\hat e_i$ (with $\hat e_i$ fixed and
$\bar e \to \infty$),
\begin{equation}
 \mathcal V\sim\bar e^{3/2},\qquad
 c\sim\bar e^{9/2},\qquad
 \mathcal V^{-1}\sim c^{-1/3}.
\end{equation}
The $c^{-1/3}$ correction was also discussed in
ref.~\cite{Aggarwal:2026hkw}. This perturbative correction is
proportional to the Euler characteristic $\chi(X)$ and therefore
vanishes for $\chi(X)=0$, as in their smooth toroidal quotient example.
Provided this correction gives the leading departure from
extremality,\footnote{Possible corrections from KK modes or from the localisation of O6-planes, whose effect on the spectrum has not been determined explicitly, could enter at relative order $(m_{\rm KK}L)^{-2} \sim c^{-2/9}$ (see also ref.~\cite{Aggarwal:2026hkw}). If they lifted the extremal relation, they would give $\gamma = 2/9$ instead, and the mixed four-point function and binding energy would remain parametrically enhanced.} we therefore have $\gamma=1/3$.

Remarkably, this is precisely the threshold at which the
one-loop triangle contribution to the three-point function
of three identical heavy operators becomes comparable to
the tree-level contribution. Indeed, applying the isolated
mixing analysis of sections~\ref{sec:mixing}
and~\ref{sec:factorization} to the $(6,3,3)$ arrangement,
we find
\begin{equation}
 |b_i|\sim c^{-1/6},\qquad
 |\mathcal A_{iii}^{\rm triangle}|\sim c^{-1/2},
 \qquad
 |\mathcal G_{iijj}^{\conn}|\sim c^{-1/3}.
\end{equation}
Thus, the three-point function of identical heavy operators
can retain its usual large-$c$ scaling despite the presence
of a nonvanishing leading extremal cubic coupling. The mixed
four-point function, however, is parametrically enhanced.
Likewise, the corresponding binding energy scales as
\begin{equation}
 |E_{jj}^{\rm bind}|\sim\frac{1}{c^{2/3}L},
\end{equation}
exceeding the gravitational estimate by a factor of $c^{1/3}$. These estimates should be understood subject to the
assumptions of the isolated mixing analysis. In particular,
the $(6,3,3)$ arrangement is degenerate with the
super-extremal $(6,2,2)$ arrangement, and a complete
treatment requires diagonalising the full mixing matrix.

In light of the present analysis, the holographic obstruction suggested
in ref.~\cite{Revello:2026yla} for DGKT vacua based on non-rigid Calabi--Yau manifolds should be revisited. While the relation between
rigidity and the vanishing of the classical extremal cubic
couplings remains unaffected, its interpretation as a
holographic obstruction requires additional physical input.
Indeed, should the nonvanishing extremal cubic couplings anticipated
in the Freund--Rubin vacua of section~\ref{ssc:FR} be confirmed, this would
suggest that parametric scale separation alone is insufficient to
imply either generalised factorisation or the weaker binding-energy
bound proposed in this work. As a final note, it would be interesting to understand whether the brane picture suggested by flux
backtracking~\cite{Apers:2025pon} provides additional constraints
on the large-$c$ behaviour of these theories. In particular, one
could ask whether the proposed D4-brane description of
DGKT~\cite{Apers:2026lgi,Apers:2026ahu} is compatible with the
parametric enhancements of the four-point function and the binding
energy discussed above.

\acknowledgments
I am especially indebted to Nikolay Bobev and Hynek Paul for countless discussions and collaboration on the related work \cite{Bobev:2025yxp}, as well as comments on the manuscript. I would also like to thank Fien Apers, Joe Conlon, G. Bruno De Luca, Carmine Montella, Muthusamy Rajaguru, Alessandro Tomasiello, Vincent Van Hemelryck, Jesse van Muiden, Thomas Van Riet and Farah Verbeure for insightful discussions, as well as the members of the Eigenvalue Gaps Collaboration. Amongst other things, this project was heavily inspired by, and grew out of, the collaboration on the related paper~\cite{EGAPS:proof}. I acknowledge support
from a junior postdoctoral fellowship of the Fonds Wetenschappelijk
Onderzoek (FWO), project number 12A1Q25N. I also acknowledge the ChatGPT for Scientists plan for providing me with access to some of the AI models used in the course of this work.\\

\noindent \textbf{AI statement:} GPT-6.3 Astra and earlier versions of ChatGPT, as well as Codex and Claude Opus 5.5, were used to develop and scrutinise parts of the argument, perform and cross-check calculations, and assist with language editing. The author takes full responsibility for the content and accuracy of this work.

\bibliographystyle{JHEP}
\bibliography{holobound}
\end{document}

%% file: figures/bulk-counting.tex
\begin{tikzpicture}[x=1cm,y=1cm,line width=.7pt,line cap=round,
                    every node/.style={font=\small}]
  \node at (0,1) {$S=cS_0$};
  \draw (2.1,1) -- (3.3,1);
  \node at (2.7,.2) {propagator $\sim c^{-1}$};
  \draw (6,1) -- (6,1.6);
  \draw (6,1) -- (5.45,.65);
  \draw (6,1) -- (6.55,.65);
  \fill (6,1) circle (1.5pt);
  \node at (6,.2) {cubic $\sim c$};
  \foreach \x/\y in {8.75/.55,8.75/1.45,9.85/.55,9.85/1.45}
    \draw (9.3,1) -- (\x,\y);
  \fill (9.3,1) circle (1.5pt);
  \node at (9.3,.2) {quartic $\sim c$};
  \draw[gray!45] (-.7,-.2) -- (10.4,-.2);
  \node at (0,-.75) {canonical};
  \node at (2.7,-.75) {$\sim1$};
  \node at (6,-.75) {$\sim c^{-1/2}$};
  \node at (9.3,-.75) {$\sim c^{-1}$};
  \node at (5,-1.5) {$\Phi=\sqrt c\,\phi:\qquad
    k\text{-point vertex}\sim c^{1-k/2}$};
\end{tikzpicture}

%% file: figures/cubic-resonance.tex
\begin{tikzpicture}[x=1cm,y=1cm,line width=.75pt,line cap=round,
                    every node/.style={font=\small},
                    light/.style={densely dashed,line width=.75pt}]
  \node at (0,2.05) {direct cubic};
  \node at (6.1,2.05) {$\phi_j$ triangle};
  \foreach \cx in {0,6.1} {
    \draw[gray!40,line width=.4pt] (\cx,0) circle (1.15);
    \foreach \ang in {90,210,330} {
      \fill ({\cx+1.15*cos(\ang)},{1.15*sin(\ang)}) circle (1.2pt);
      \node at ({\cx+1.5*cos(\ang)},{1.5*sin(\ang)}) {$\phi_i$};
    }
  }
  \foreach \ang in {90,210,330}
    \draw (0,0) -- ({1.15*cos(\ang)},{1.15*sin(\ang)});
  \fill (0,0) circle (1.7pt);
  \foreach \ang/\name in {90/T,210/L,330/R} {
    \coordinate (\name) at ({6.1+.65*cos(\ang)},{.65*sin(\ang)});
    \draw[resonant] (\name) -- ({6.1+1.15*cos(\ang)},{1.15*sin(\ang)});
    \fill[extremal] (\name) circle (2.5pt);
  }
  \draw[light] (T) -- (L) -- (R) -- cycle;
  \node at (6.1,.05) {$\phi_j$};
\end{tikzpicture}

%% file: figures/quartic-resonance.tex
\begin{tikzpicture}[x=1cm,y=1cm,line width=.75pt,line cap=round,
                    every node/.style={font=\small},
                    light/.style={densely dashed,line width=.75pt}]
  \node at (0,1.85) {quartic contact};
  \node at (6.1,1.85) {$\phi_j$ exchange};
  \foreach \cx in {0,6.1} {
    \draw[gray!40,line width=.4pt] (\cx,0) circle (1.25);
    \foreach \ang in {45,135,225,315}
      \fill ({\cx+1.25*cos(\ang)},{1.25*sin(\ang)}) circle (1.2pt);
    \foreach \ang in {45,135}
      \node at ({\cx+1.55*cos(\ang)},{1.55*sin(\ang)}) {$\phi_i$};
    \foreach \ang in {225,315}
      \node at ({\cx+1.55*cos(\ang)},{1.55*sin(\ang)}) {$\phi_j$};
  }
  \foreach \ang in {45,135}
    \draw (0,0) -- ({1.25*cos(\ang)},{1.25*sin(\ang)});
  \foreach \ang in {225,315}
    \draw[light] (0,0) -- ({1.25*cos(\ang)},{1.25*sin(\ang)});
  \fill (0,0) circle (1.7pt);
  \draw[resonant] (5.55,0) -- ({6.1+1.25*cos(135)},{1.25*sin(135)});
  \draw[resonant] (6.65,0) -- ({6.1+1.25*cos(45)},{1.25*sin(45)});
  \draw[light] (5.55,0) -- ({6.1+1.25*cos(225)},{1.25*sin(225)});
  \draw[light] (6.65,0) -- ({6.1+1.25*cos(315)},{1.25*sin(315)});
  \draw[light] (5.55,0) -- (6.65,0) node[midway,above] {$\phi_j$};
  \fill[extremal] (5.55,0) circle (2.5pt);
  \fill[extremal] (6.65,0) circle (2.5pt);
\end{tikzpicture}

%% file: figures/resonant-bubbles.tex
\begin{tikzpicture}[x=1cm,y=1cm,line width=.8pt,line cap=round,
                    every node/.style={font=\small},
                    light/.style={densely dashed,line width=.65pt}]
  \draw (0,0) -- (1.2,0);
  \node at (.6,.4) {$\Phi_i$};
  \node at (.6,-1) {$G_i$};
  \node at (1.7,0) {$+$};
  \draw (2.2,0) -- (2.8,0);
  \draw (3.8,0) -- (4.4,0);
  \draw[light] (2.8,0) .. controls (2.9,.75) and (3.7,.75) .. (3.8,0);
  \draw[light] (2.8,0) .. controls (2.9,-.75) and (3.7,-.75) .. (3.8,0);
  \fill[extremal] (2.8,0) circle (2.3pt);
  \fill[extremal] (3.8,0) circle (2.3pt);
  \node at (3.3,.85) {$\Phi_j\Phi_j$};
  \node at (3.3,-1) {$G_i\Sigma_iG_i$};
  \node at (4.9,0) {$+$};
  \draw (5.4,0) -- (6,0);
  \draw (7,0) -- (7.6,0);
  \draw (8.6,0) -- (9.2,0);
  \foreach \a/\b in {6/7,7.6/8.6} {
    \draw[light] (\a,0) .. controls ({\a+.1},.75) and ({\b-.1},.75) .. (\b,0);
    \draw[light] (\a,0) .. controls ({\a+.1},-.75) and ({\b-.1},-.75) .. (\b,0);
    \fill[extremal] (\a,0) circle (2.3pt);
    \fill[extremal] (\b,0) circle (2.3pt);
  }
  \node at (7.3,-1) {$G_i\Sigma_iG_i\Sigma_iG_i$};
  \node at (9.8,0) {$+\ \cdots$};
\end{tikzpicture}

%% file: holobound.bib
@article{Bobev:2025yxp,
    author = "Bobev, Nikolay and Paul, Hynek and Revello, Filippo",
    title = "{Holographic Constraint on Scale Separation}",
    eprint = "2512.11031",
    archivePrefix = "arXiv",
    primaryClass = "hep-th",
    doi = "10.1103/8bj1-yn3y",
    journal = "Phys. Rev. Lett.",
    volume = "136",
    number = "18",
    pages = "181601",
    year = "2026"
}

@article{Aprile:2018efk,
    author = "Aprile, Francesco and Drummond, James and Heslop, Paul and Paul, Hynek",
    title = "{Double-trace spectrum of $N=4$ supersymmetric Yang-Mills theory at strong coupling}",
    eprint = "1802.06889",
    archivePrefix = "arXiv",
    primaryClass = "hep-th",
    doi = "10.1103/PhysRevD.98.126008",
    journal = "Phys. Rev. D",
    volume = "98",
    number = "12",
    pages = "126008",
    year = "2018"
}

@article{Aprile:2019rep,
    author = "Aprile, Francesco and Drummond, James and Heslop, Paul and Paul, Hynek",
    title = "{One-loop amplitudes in AdS$_{5}${\texttimes}S$^{5}$ supergravity from $ \mathcal{N} $ = 4 SYM at strong coupling}",
    eprint = "1912.01047",
    archivePrefix = "arXiv",
    primaryClass = "hep-th",
    doi = "10.1007/JHEP03(2020)190",
    journal = "JHEP",
    volume = "03",
    pages = "190",
    year = "2020"
}

@article{Aprile:2020uxk,
    author = "Aprile, F. and Drummond, J. M. and Heslop, P. and Paul, H. and Sanfilippo, F. and Santagata, M. and Stewart, A.",
    title = "{Single particle operators and their correlators in free $ \mathcal{N} $ = 4 SYM}",
    eprint = "2007.09395",
    archivePrefix = "arXiv",
    primaryClass = "hep-th",
    doi = "10.1007/JHEP11(2020)072",
    journal = "JHEP",
    volume = "11",
    pages = "072",
    year = "2020"
}

@article{Korchemsky:2015cyx,
    author = "Korchemsky, G. P.",
    title = "{On level crossing in conformal field theories}",
    eprint = "1512.05362",
    archivePrefix = "arXiv",
    primaryClass = "hep-th",
    reportNumber = "IPHT-T15-213",
    doi = "10.1007/JHEP03(2016)212",
    journal = "JHEP",
    volume = "03",
    pages = "212",
    year = "2016"
}

@article{Castro:2024cmf,
    author = "Castro, Alejandra and Martinez, Pedro J.",
    title = "{Revisiting extremal couplings in AdS/CFT}",
    eprint = "2409.15410",
    archivePrefix = "arXiv",
    primaryClass = "hep-th",
    doi = "10.1007/JHEP12(2024)157",
    journal = "JHEP",
    volume = "12",
    pages = "157",
    year = "2024"
}

@inbook{Polchinski:2009ch,
    author = "Polchinski, Joseph and Silverstein, Eva",
    editor = "Rebhan, Anton and Katzarkov, Ludmil and Knapp, Johanna and Rashkov, Radoslav and Scheidegger, Emanuel",
    title = "{Dual Purpose Landscaping Tools: Small Extra Dimensions in AdS/CFT}",
    booktitle = "{Strings, gauge fields, and the geometry behind}: {The legacy of Maximilian Kreuzer}",
    eprint = "0908.0756",
    archivePrefix = "arXiv",
    primaryClass = "hep-th",
    reportNumber = "NSF-KITP-09-151, SU-ITP-09-38, SLAC-PUB-13748",
    doi = "10.1142/9789814412551_0018",
    pages = "365--390",
    month = "8",
    year = "2009"
}

@article{Conlon:2020wmc,
    author = "Conlon, Joseph P. and Revello, Filippo",
    title = "{Moduli Stabilisation and the Holographic Swampland}",
    eprint = "2006.01021",
    archivePrefix = "arXiv",
    primaryClass = "hep-th",
    doi = "10.31526/lhep.2020.171",
    journal = "LHEP",
    volume = "2020",
    pages = "171",
    year = "2020"
}

@article{Lust:2019zwm,
    author = {L{\"u}st, Dieter and Palti, Eran and Vafa, Cumrun},
    title = "{AdS and the Swampland}",
    eprint = "1906.05225",
    archivePrefix = "arXiv",
    primaryClass = "hep-th",
    doi = "10.1016/j.physletb.2019.134867",
    journal = "Phys. Lett. B",
    volume = "797",
    pages = "134867",
    year = "2019"
}

@article{Conlon:2021cjk,
    author = "Conlon, Joseph P. and Ning, Sirui and Revello, Filippo",
    title = "{Exploring the holographic Swampland}",
    eprint = "2110.06245",
    archivePrefix = "arXiv",
    primaryClass = "hep-th",
    doi = "10.1007/JHEP04(2022)117",
    journal = "JHEP",
    volume = "04",
    pages = "117",
    year = "2022"
}

@article{Apers:2022tfm,
    author = "Apers, Fien and Conlon, Joseph P. and Ning, Sirui and Revello, Filippo",
    title = "{Integer conformal dimensions for type IIa flux vacua}",
    eprint = "2202.09330",
    archivePrefix = "arXiv",
    primaryClass = "hep-th",
    doi = "10.1103/PhysRevD.105.106029",
    journal = "Phys. Rev. D",
    volume = "105",
    number = "10",
    pages = "106029",
    year = "2022"
}

@article{DeWolfe:2005uu,
    author = "DeWolfe, Oliver and Giryavets, Alexander and Kachru, Shamit and Taylor, Washington",
    title = "{Type IIA moduli stabilization}",
    eprint = "hep-th/0505160",
    archivePrefix = "arXiv",
    reportNumber = "MIT-CTP-3640, PUPT-2161, SU-ITP-05-16, SLAC-PUB-11153",
    doi = "10.1088/1126-6708/2005/07/066",
    journal = "JHEP",
    volume = "07",
    pages = "066",
    year = "2005"
}

@article{Conlon:2018vov,
    author = "Conlon, Joseph P. and Quevedo, Fernando",
    title = "{Putting the Boot into the Swampland}",
    eprint = "1811.06276",
    archivePrefix = "arXiv",
    primaryClass = "hep-th",
    doi = "10.1007/JHEP03(2019)005",
    journal = "JHEP",
    volume = "03",
    pages = "005",
    year = "2019"
}

@article{Kachru:2003aw,
    author = "Kachru, Shamit and Kallosh, Renata and Linde, Andrei D. and Trivedi, Sandip P.",
    title = "{De Sitter vacua in string theory}",
    eprint = "hep-th/0301240",
    archivePrefix = "arXiv",
    reportNumber = "SLAC-PUB-9630, SU-ITP-03-01, TIFR-TH-03-03",
    doi = "10.1103/PhysRevD.68.046005",
    journal = "Phys. Rev. D",
    volume = "68",
    pages = "046005",
    year = "2003"
}

@article{Balasubramanian:2005zx,
    author = "Balasubramanian, Vijay and Berglund, Per and Conlon, Joseph P. and Quevedo, Fernando",
    title = "{Systematics of moduli stabilisation in Calabi-Yau flux compactifications}",
    eprint = "hep-th/0502058",
    archivePrefix = "arXiv",
    reportNumber = "DAMTP-2005-10, UNH-05-01, UPR-1109-T",
    doi = "10.1088/1126-6708/2005/03/007",
    journal = "JHEP",
    volume = "03",
    pages = "007",
    year = "2005"
}

@article{Farakos:2020phe,
    author = "Farakos, Fotis and Tringas, George and Van Riet, Thomas",
    title = "{No-scale and scale-separated flux vacua from IIA on {$G_2$} orientifolds}",
    eprint = "2005.05246",
    archivePrefix = "arXiv",
    primaryClass = "hep-th",
    doi = "10.1140/epjc/s10052-020-8247-5",
    journal = "Eur. Phys. J. C",
    volume = "80",
    number = "7",
    pages = "659",
    year = "2020"
}

@article{VanHemelryck:2025qok,
    author = "Van Hemelryck, Vincent",
    title = "{Supersymmetric scale-separated AdS$_{3}$ orientifold vacua of type IIB}",
    eprint = "2502.04791",
    archivePrefix = "arXiv",
    primaryClass = "hep-th",
    reportNumber = "UUITP-04/25",
    doi = "10.1007/JHEP10(2025)109",
    journal = "JHEP",
    volume = "10",
    pages = "109",
    year = "2025"
}

@article{Cribiori:2022trc,
    author = "Cribiori, Niccol{\`o} and Dall'Agata, Gianguido",
    title = "{Weak gravity versus scale separation}",
    eprint = "2203.05559",
    archivePrefix = "arXiv",
    primaryClass = "hep-th",
    reportNumber = "MPP-2022-26",
    doi = "10.1007/JHEP06(2022)006",
    journal = "JHEP",
    volume = "06",
    pages = "006",
    year = "2022"
}

@article{Collins:2022nux,
    author = "Collins, Tristan C. and Jafferis, Daniel and Vafa, Cumrun and Xu, Kai and Yau, Shing-Tung",
    title = "{On Upper Bounds in Dimension Gaps of CFT's}",
    eprint = "2201.03660",
    archivePrefix = "arXiv",
    primaryClass = "hep-th",
    month = "1",
    year = "2022"
}

@article{Heemskerk:2009pn,
    author = "Heemskerk, Idse and Penedones, Joao and Polchinski, Joseph and Sully, James",
    title = "{Holography from Conformal Field Theory}",
    eprint = "0907.0151",
    archivePrefix = "arXiv",
    primaryClass = "hep-th",
    reportNumber = "NSF-KITP-09-110",
    doi = "10.1088/1126-6708/2009/10/079",
    journal = "JHEP",
    volume = "10",
    pages = "079",
    year = "2009"
}

@article{Alday:2019qrf,
    author = "Alday, Luis F. and Perlmutter, Eric",
    title = "{Growing Extra Dimensions in AdS/CFT}",
    eprint = "1906.01477",
    archivePrefix = "arXiv",
    primaryClass = "hep-th",
    reportNumber = "CALT-TH 2019-018",
    doi = "10.1007/JHEP08(2019)084",
    journal = "JHEP",
    volume = "08",
    pages = "084",
    year = "2019"
}

@article{Revello:2026opc,
    author = "Revello, Filippo and Verbeure, Farah",
    title = "{A note on the holographic consistency of DGKT-type vacua with $h^{2,1}=0$}",
    eprint = "2606.30341",
    archivePrefix = "arXiv",
    primaryClass = "hep-th",
    month = "6",
    year = "2026"
}

@article{Revello:2026eqp,
    author = "Revello, Filippo and Van Hemelryck, Vincent",
    title = "{Broken and restored: a holographic constraint for AdS vacua with orbifolds}",
    eprint = "2605.07464",
    archivePrefix = "arXiv",
    primaryClass = "hep-th",
    reportNumber = "UUITP-06/26",
    month = "5",
    year = "2026"
}

@article{Revello:2026yla,
    author = "Revello, Filippo and Van Hemelryck, Vincent",
    title = "{$\mathcal{N}=1$ spectra, cubic couplings and the rigid fate of DGKT}",
    eprint = "2607.00789",
    archivePrefix = "arXiv",
    primaryClass = "hep-th",
    reportNumber = "UUITP-16/26",
    doi = "10.21468/SciPostPhys.21.5.129",
    journal = "SciPost Phys.",
    volume = "21",
    pages = "129",
    year = "2026"
}

@article{Tringas:2025bwe,
    author = "Tringas, George and Wrase, Timm",
    title = "{Classical scale-separated AdS$_3$ vacua in heterotic string theory}",
    eprint = "2511.07781",
    archivePrefix = "arXiv",
    primaryClass = "hep-th",
    month = "11",
    year = "2025"
}

@article{Miao:2025rgf,
    author = "Miao, Zheng and Rajaguru, Muthusamy and Tringas, George and Wrase, Timm",
    title = "{T-dualities and scale-separated AdS$_{3}$ in type I}",
    eprint = "2509.12801",
    archivePrefix = "arXiv",
    primaryClass = "hep-th",
    doi = "10.1007/JHEP07(2026)204",
    journal = "JHEP",
    volume = "07",
    pages = "204",
    year = "2026"
}

@article{Montero:2022ghl,
    author = "Montero, Miguel and Ro{\v{c}}ek, Martin and Vafa, Cumrun",
    title = "{Pure supersymmetric AdS and the Swampland}",
    eprint = "2212.01697",
    archivePrefix = "arXiv",
    primaryClass = "hep-th",
    doi = "10.1007/JHEP01(2023)094",
    journal = "JHEP",
    volume = "01",
    pages = "094",
    year = "2023"
}

@article{Klebanov:1998hh,
    author = "Klebanov, Igor R. and Witten, Edward",
    title = "{Superconformal field theory on three-branes at a Calabi-Yau singularity}",
    eprint = "hep-th/9807080",
    archivePrefix = "arXiv",
    reportNumber = "IASSNS-HEP-98-64, PUPT-1804",
    doi = "10.1016/S0550-3213(98)00654-3",
    journal = "Nucl. Phys. B",
    volume = "536",
    pages = "199--218",
    year = "1998"
}

@article{Cassani:2010na,
    author = "Cassani, Davide and Faedo, Anton F.",
    title = "{A Supersymmetric consistent truncation for conifold solutions}",
    eprint = "1008.0883",
    archivePrefix = "arXiv",
    primaryClass = "hep-th",
    reportNumber = "DFPD-2010-TH-14",
    doi = "10.1016/j.nuclphysb.2010.10.010",
    journal = "Nucl. Phys. B",
    volume = "843",
    pages = "455--484",
    year = "2011"
}

@article{Aggarwal:2026hkw,
    author = "Aggarwal, Aviral and Cribiori, Niccol{\`o} and Farakos, Fotis and Zarafonitis, Alexandros",
    title = "{Smooth Scale Separation and Holography}",
    eprint = "2611.38944",
    archivePrefix = "arXiv",
    primaryClass = "hep-th",
    month = "11",
    year = "2026"
}

@article{Chester:2025wti,
    author = "Chester, Shai M. and Mouland, Rishi and van Muiden, Jesse",
    title = "{Extremal couplings, graviton exchange, and gluon scattering in AdS}",
    eprint = "2505.23948",
    archivePrefix = "arXiv",
    primaryClass = "hep-th",
    doi = "10.1007/JHEP10(2025)027",
    journal = "JHEP",
    volume = "10",
    pages = "027",
    year = "2025"
}

@article{Chester:2025jxg,
    author = "Chester, Shai M. and Mouland, Rishi and van Muiden, Jesse and Virally, Cl{\'e}ment",
    title = "{Extremal couplings and gluon scattering in M-theory}",
    eprint = "2512.04057",
    archivePrefix = "arXiv",
    primaryClass = "hep-th",
    doi = "10.1007/JHEP06(2026)090",
    journal = "JHEP",
    volume = "06",
    pages = "090",
    year = "2026"
}

@article{Mouland:2026epb,
    author = "Mouland, Rishi",
    title = "{Extremal Couplings and Scale Separation in AdS}",
    eprint = "2612.24438",
    archivePrefix = "arXiv",
    primaryClass = "hep-th",
    reportNumber = "Imperial-TP-2026-RM-2",
    month = "12",
    year = "2026"
}

@article{Aharony:2021mpc,
    author = "Aharony, Ofer and Palti, Eran",
    title = "{Convexity of charged operators in CFTs and the weak gravity conjecture}",
    eprint = "2108.04594",
    archivePrefix = "arXiv",
    primaryClass = "hep-th",
    doi = "10.1103/PhysRevD.104.126005",
    journal = "Phys. Rev. D",
    volume = "104",
    number = "12",
    pages = "126005",
    year = "2021"
}

@article{Andriolo:2022hax,
    author = "Andriolo, Stefano and Michel, Marco and Palti, Eran",
    title = "{Self-binding energies in AdS}",
    eprint = "2211.04477",
    archivePrefix = "arXiv",
    primaryClass = "hep-th",
    doi = "10.1007/JHEP02(2023)078",
    journal = "JHEP",
    volume = "02",
    pages = "078",
    year = "2023"
}

@article{Orlando:2026jzp,
    author = "Orlando, Domenico and Petri, Nicol{\`o}",
    title = "{Towards a holographic interpretation of the Weak Gravity Conjecture}",
    eprint = "2612.08194",
    archivePrefix = "arXiv",
    primaryClass = "hep-th",
    month = "12",
    year = "2026"
}

@misc{EGAPS:proof,
    author = "{Eigenvalue Gaps Collaboration}",
    title = "{Collapsing Einstein spaces, spectral gaps and scale separation}",
    note = "to appear"
}

@article{Plauschinn:2022ztd,
    author = "Plauschinn, Erik",
    title = "{Mass spectrum of type IIB flux compactifications {\textemdash} comments on AdS vacua and conformal dimensions}",
    eprint = "2210.04528",
    archivePrefix = "arXiv",
    primaryClass = "hep-th",
    doi = "10.1007/JHEP02(2023)257",
    journal = "JHEP",
    volume = "02",
    pages = "257",
    year = "2023"
}

@article{Bobev:2025gzu,
    author = "Bobev, Nikolay and Paul, Hynek",
    title = "{Holographic correlators beyond maximal supersymmetry}",
    eprint = "2505.20400",
    archivePrefix = "arXiv",
    primaryClass = "hep-th",
    doi = "10.1007/JHEP09(2025)087",
    journal = "JHEP",
    volume = "09",
    pages = "087",
    year = "2025"
}

@article{DHoker:1999jke,
    author = "D'Hoker, Eric and Freedman, Daniel Z. and Mathur, Samir D. and Matusis, Alec and Rastelli, Leonardo",
    editor = "Shifman, Mikhail A.",
    title = "{Extremal correlators in the AdS / CFT correspondence}",
    eprint = "hep-th/9908160",
    archivePrefix = "arXiv",
    reportNumber = "MIT-CTP-2893, UCLA-99-TEP-27",
    doi = "10.1142/9789812793850_0020",
    pages = "332--360",
    month = "8",
    year = "1999"
}

@article{Minahan:2014usa,
    author = "Minahan, Joseph A. and Pereira, Raul",
    title = "{Three-point correlators from string amplitudes: Mixing and Regge spins}",
    eprint = "1410.4746",
    archivePrefix = "arXiv",
    primaryClass = "hep-th",
    reportNumber = "UUITP-12-14",
    doi = "10.1007/JHEP04(2015)134",
    journal = "JHEP",
    volume = "04",
    pages = "134",
    year = "2015"
}

@article{Fitzpatrick:2010zm,
    author = "Fitzpatrick, A. Liam and Katz, Emanuel and Poland, David and Simmons-Duffin, David",
    title = "{Effective Conformal Theory and the Flat-Space Limit of AdS}",
    eprint = "1007.2412",
    archivePrefix = "arXiv",
    primaryClass = "hep-th",
    reportNumber = "BUHET-07-14-10",
    doi = "10.1007/JHEP07(2011)023",
    journal = "JHEP",
    volume = "07",
    pages = "023",
    year = "2011"
}

@article{Apers:2025pon,
    author = "Apers, Fien and Montero, Miguel and Valenzuela, Irene",
    title = "{Backtracking AdS flux vacua}",
    eprint = "2506.03314",
    archivePrefix = "arXiv",
    primaryClass = "hep-th",
    reportNumber = "CERN-TH-2025-109, IFT-25-062",
    doi = "10.1007/JHEP03(2026)161",
    journal = "JHEP",
    volume = "03",
    pages = "161",
    year = "2026"
}

@article{Apers:2026lgi,
    author = "Apers, Fien",
    title = "{On the DGKT brane dual and its decoupling}",
    eprint = "2601.15093",
    archivePrefix = "arXiv",
    primaryClass = "hep-th",
    doi = "10.1007/JHEP09(2026)157",
    journal = "JHEP",
    volume = "09",
    pages = "157",
    year = "2026"
}

@article{Apers:2026ahu,
    author = "Apers, Fien and S{\'a}nchez Gonz{\'a}lez, Noelia",
    title = "{Low-energy brane decoupling in AdS flux vacua}",
    eprint = "2609.17342",
    archivePrefix = "arXiv",
    primaryClass = "hep-th",
    month = "9",
    year = "2026"
}

@article{Lust:2022lfc,
    author = {L{\"u}st, Severin and Vafa, Cumrun and Wiesner, Max and Xu, Kai},
    title = "{Holography and the KKLT scenario}",
    eprint = "2204.07171",
    archivePrefix = "arXiv",
    primaryClass = "hep-th",
    doi = "10.1007/JHEP10(2022)188",
    journal = "JHEP",
    volume = "10",
    pages = "188",
    year = "2022"
}

@article{Bena:2024are,
    author = {Bena, Iosif and Li, Yixuan and L{\"u}st, Severin},
    title = "{{KKLT} Ex Nihilo}",
    eprint = "2410.22400",
    archivePrefix = "arXiv",
    primaryClass = "hep-th",
    doi = "10.1103/gcyw-pc83",
    journal = "Phys. Rev. D",
    volume = "113",
    number = "4",
    pages = "046013",
    year = "2026"
}

@article{Cribiori:2021djm,
    author = "Cribiori, Niccol{\`o} and Junghans, Daniel and Van Hemelryck, Vincent and Van Riet, Thomas and Wrase, Timm",
    title = "{Scale-separated {AdS$_4$} vacua of IIA orientifolds and M-theory}",
    eprint = "2107.00019",
    archivePrefix = "arXiv",
    primaryClass = "hep-th",
    reportNumber = "UUITP-29/21",
    doi = "10.1103/PhysRevD.104.126014",
    journal = "Phys. Rev. D",
    volume = "104",
    number = "12",
    pages = "126014",
    year = "2021"
}

@article{VanHemelryck:2024bas,
    author = "Van Hemelryck, Vincent",
    title = "{Weak {$G_2$} manifolds and scale separation in M-theory from type IIA backgrounds}",
    eprint = "2408.16609",
    archivePrefix = "arXiv",
    primaryClass = "hep-th",
    reportNumber = "UUITP-25/24",
    doi = "10.1103/PhysRevD.110.106013",
    journal = "Phys. Rev. D",
    volume = "110",
    number = "10",
    pages = "106013",
    year = "2024"
}

@article{Montero:2024qtz,
    author = "Montero, Miguel and Valenzuela, Irene",
    title = "{Quantum corrections to DGKT and the Weak Gravity Conjecture}",
    eprint = "2412.00189",
    archivePrefix = "arXiv",
    primaryClass = "hep-th",
    reportNumber = "IFT-24-155, CERN-TH-2024-190",
    doi = "10.1007/JHEP07(2025)057",
    journal = "JHEP",
    volume = "07",
    pages = "057",
    year = "2025"
}

@article{Arboleya:2026irl,
    author = "Arboleya, {\'A}lvaro and Guarino, Adolfo and Rold{\'a}n-Dom{\'\i}nguez, Clara and Sudano, Giuseppe",
    title = "{On the branes behind scale-separated AdS$_{3}$ flux vacua}",
    eprint = "2606.14469",
    archivePrefix = "arXiv",
    primaryClass = "hep-th",
    doi = "10.1007/JHEP09(2026)279",
    journal = "JHEP",
    volume = "09",
    pages = "279",
    year = "2026"
}

@article{Apers:2022vfp,
    author = "Apers, Fien",
    title = "{Aspects of AdS flux vacua with integer conformal dimensions}",
    eprint = "2211.04187",
    archivePrefix = "arXiv",
    primaryClass = "hep-th",
    doi = "10.1007/JHEP05(2023)040",
    journal = "JHEP",
    volume = "05",
    pages = "040",
    year = "2023"
}

@article{Apers:2022zjx,
    author = "Apers, Fien and Montero, Miguel and Van Riet, Thomas and Wrase, Timm",
    title = "{Comments on classical AdS flux vacua with scale separation}",
    eprint = "2202.00682",
    archivePrefix = "arXiv",
    primaryClass = "hep-th",
    doi = "10.1007/JHEP05(2022)167",
    journal = "JHEP",
    volume = "05",
    pages = "167",
    year = "2022"
}

@article{Arboleya:2024vnp,
    author = "Arboleya, {\'A}lvaro and Guarino, Adolfo and Morittu, Matteo",
    title = "{Type II orientifold flux vacua in 3D}",
    eprint = "2408.01403",
    archivePrefix = "arXiv",
    primaryClass = "hep-th",
    doi = "10.1007/JHEP12(2024)087",
    journal = "JHEP",
    volume = "12",
    pages = "087",
    year = "2024"
}

@article{Farakos:2025bwf,
    author = "Farakos, Fotis and Tringas, George",
    title = "{Integer dual dimensions in scale-separated AdS$_{3}$ from massive IIA}",
    eprint = "2502.08215",
    archivePrefix = "arXiv",
    primaryClass = "hep-th",
    doi = "10.1007/JHEP06(2025)130",
    journal = "JHEP",
    volume = "06",
    pages = "130",
    year = "2025"
}

@article{Quirant:2022fpn,
    author = "Quirant, Joan",
    title = "{Noninteger conformal dimensions for type IIA flux vacua}",
    eprint = "2204.00014",
    archivePrefix = "arXiv",
    primaryClass = "hep-th",
    reportNumber = "IFT-UAM/CSIC-22-35",
    doi = "10.1103/PhysRevD.106.066017",
    journal = "Phys. Rev. D",
    volume = "106",
    number = "6",
    pages = "066017",
    year = "2022"
}

@article{Arkani-Hamed:2006emk,
    author = "Arkani-Hamed, Nima and Motl, Lubos and Nicolis, Alberto and Vafa, Cumrun",
    title = "{The String landscape, black holes and gravity as the weakest force}",
    eprint = "hep-th/0601001",
    archivePrefix = "arXiv",
    reportNumber = "HUTP-05-A0057",
    doi = "10.1088/1126-6708/2007/06/060",
    journal = "JHEP",
    volume = "06",
    pages = "060",
    year = "2007"
}

@article{DHoker:2000pvz,
    author = "D'Hoker, Eric and Pioline, Boris",
    title = {{Near extremal correlators and generalized consistent truncation for {AdS$_{4|7} \times S^{7|4}$}}},
    eprint = "hep-th/0006103",
    archivePrefix = "arXiv",
    reportNumber = "UCLA-00-TEP-19, HUTP-00-A024, LPTHE-00-25",
    doi = "10.1088/1126-6708/2000/07/021",
    journal = "JHEP",
    volume = "07",
    pages = "021",
    year = "2000"
}

@article{Duboeuf:2023cth,
    author = "Duboeuf, Bastien and Malek, Emanuel and Samtleben, Henning",
    title = "{Cubic and higher-order supergravity couplings for AdS vacua using Exceptional Field Theory}",
    eprint = "2311.00742",
    archivePrefix = "arXiv",
    primaryClass = "hep-th",
    reportNumber = "HU-EP-23/60",
    doi = "10.1007/JHEP05(2024)214",
    journal = "JHEP",
    volume = "05",
    pages = "214",
    year = "2024"
}
